\pdfoutput=1
\documentclass[11pt,letterpaper]{article}

\usepackage[T1]{fontenc}
\usepackage[utf8]{inputenc}
\usepackage{lmodern}
\usepackage{microtype}
\usepackage[left=1.0in,right=1.0in,top=0.92in,bottom=0.92in]{geometry}
\usepackage{amsmath,amssymb,amsthm,mathtools}
\usepackage{booktabs,array,tabularx,multirow}
\usepackage{graphicx}
\usepackage[dvipsnames]{xcolor}
\usepackage{caption}
\usepackage{enumitem}
\usepackage{placeins}
\usepackage[round,authoryear]{natbib}
\usepackage{xurl}
\usepackage{hyperref}

\definecolor{navy}{HTML}{16364A}
\definecolor{slate}{HTML}{4A6572}

\hypersetup{
  colorlinks=true,
  linkcolor=navy,
  citecolor=navy,
  urlcolor=navy,
  pdftitle={When Does Hindsight Supervision Help Commodity Futures Forecasting? Evidence from Matched Neural Controls, Latent Factor Audits, and Signal-to-Noise Transitions},
  pdfauthor={Abhijit Gupta}
}

\setlist{itemsep=2pt,topsep=4pt}

\newcommand{\R}{\mathbb{R}}
\newcommand{\E}{\mathbb{E}}
\newcommand{\Var}{\operatorname{Var}}
\newcommand{\tr}{\operatorname{tr}}
\newcommand{\rmse}{\operatorname{RMSE}}
\newcommand{\mse}{\operatorname{MSE}}
\newcommand{\op}{\mathrm{op}}

\newtheorem{proposition}{Proposition}
\newtheorem{remark}{Remark}

\graphicspath{{figures/}}

\begin{document}

\begin{center}
{\LARGE\bfseries When Does Hindsight Supervision Help Commodity Futures Forecasting?\\[3pt]
\Large Evidence from Matched Neural Controls, Latent Factor Audits,\\[1pt]
and Signal-to-Noise Transitions\par}
\vspace{0.9em}
{\large Abhijit Gupta, PhD}\par
\vspace{0.25em}
\href{mailto:abhijit.gupta_in@outlook.com}{\nolinkurl{abhijit.gupta_in@outlook.com}}
\quad$\cdot$\quad
\href{https://orcid.org/0000-0002-6292-3789}{ORCID 0000-0002-6292-3789}\par
\vspace{0.4em}
{\small\color{slate} December 2026}
\end{center}

\vspace{0.4em}
\begin{abstract}
Training a neural forecaster with a hindsight teacher applies learning using privileged information to time series. During training, an iterative solver refines a sparse latent code from realized future targets while an amortized encoder predicts that code from history alone; at issue time, only the causal encoder and decoder run. We evaluate whether this improves deployed commodity futures forecasts or recovers stable economic factors across fifteen public daily futures markets (2007--2026) using purged rolling splits, matched directly supervised controls, and held-out factor diagnostics. On copper, WTI crude oil, and gold, giving the compact teacher realized targets cuts in-sample reconstruction RMSE by roughly 70\%. At deployment, however, those gains vanish. Matched direct supervision beats the teacher in nearly all historical cells, no-change persistence beats both neural models across historical and 2026 periods, and zeroing the predicted code lowers error in most cells. Model rankings also reverse between joint-channel and channel-independent patch baselines and disappear once linear Ridge regularization is no longer boundary-constrained. Out-of-sample factor tests find weak cross-seed stability, negligible correlation with crude inventory changes, and perturbation sign flips across refits. Across twelve transfer markets and a larger dual-LSTM, raw teacher edges disappear under amplitude calibration or validation shrinkage, while persistence remains undefeated on protected 2026 outcomes against a pooled redesign and \texttt{Chronos-Bolt-Tiny}. A synthetic experiment reconciles these results: hindsight supervision helps in a pure bottleneck at higher predictability, but fails at commodity-like signal levels or when a parallel history branch absorbs predictable variance.
\end{abstract}

\section{Introduction}
\label{sec:intro}

During historical training of a financial time-series forecaster, the entire future price path following each training origin is already observed. One approach to using that information, known as \emph{hindsight supervision} or \emph{learning with privileged information} \citep{vapnik2009privileged,karlsson2022privileged}, trains a hindsight teacher that refines a sparse latent code against the realized future trajectory while an amortized encoder learns to predict that code from past observations alone. At forecast issue time, the realized path is unavailable, so only the causal encoder and decoder run in a single forward pass.

Whether this asymmetric training rule improves deployed commodity forecasts is an open empirical question. Because the teacher observes the same target vector already available to a directly supervised forecaster, its net effect under finite capacity and noisy financial returns is ambiguous: it may organize multi-horizon structure more effectively, act primarily as an implicit regularizer that shrinks noisy predictions, or pull the encoder toward unpredictable price innovations. Separating those mechanisms requires a matched directly supervised control that shares identical inputs, architecture, parameter count, initialization, minibatch order, and validation selection. It also requires post-estimation interventions that zero out the issued latent code while holding fitted weights fixed, alongside amplitude-calibration controls that distinguish representation learning from forecast-size shrinkage.

Sparse latent codes also attract post hoc economic interpretations, with individual coordinates often labeled as inventory, monetary-policy, or supply factors. Yet a coordinate can shift a fitted forecast without tracking any stable economic variable out of sample. Testing factor stability therefore requires held-out checks: preserving coordinate identity and sign across random seeds, measuring associations against external physical series (such as weekly U.S.\ commercial crude oil stocks) on dates excluded from coordinate selection, and verifying whether perturbing a coordinate inside the decoder shifts forecasts in a consistent direction across refits.

Evaluating neural forecasters on daily commodity futures raises additional benchmark hazards. Apparent advantages over one neural baseline can invert completely against another, as occurs between joint-channel and channel-independent patch attention. Under-regularized linear baselines can likewise make simple models appear weak when their penalty grid saturates at its upper bound, and vendor-spliced front-month quote histories jump across delivery contracts (a distinct target-definition problem examined in a separate companion study; \citealp{gupta2026rolls}).

We ground our analysis in publicly accessible market and macroeconomic records covering fifteen daily commodity futures markets over 2007--2026, supplemented by a three-market contract-identified sensitivity check over 2004--2024. Every raw input snapshot, purged split boundary, dated forecast ledger, diagnostic script, and checksum is archived in the public replication repository (\url{https://github.com/abhijitmjj/SLFF}) so that every table, figure, and statistical test can be reproduced independently.

Our empirical and theoretical findings clarify why hindsight supervision appears persuasive in-sample yet fails to deliver reliable out-of-sample gains in daily commodity futures. On the theoretical side (Section~\ref{sec:method}), we prove linear convergence and a computable strong-convexity optimality certificate for the compact linear-dictionary solver (Proposition~\ref{prop:solver}). Using a conditional-variance decomposition and an exact orthogonal-dictionary fixed point, we also show that encoder--teacher alignment can tighten arbitrarily without changing the deployed forecast (Proposition~\ref{prop:alignment}), and we state the exact MSE decomposition linking issued code corrections to forecast risk (Proposition~\ref{prop:mse-decomp}).

In development tests on copper, WTI crude oil, and gold, supplying realized targets to the compact teacher cuts in-sample reconstruction error by roughly 70\%, with ten proximal steps certified close to the inner convex optimum (Section~\ref{sec:dev-results}). At deployment, however, matched direct supervision outperforms the teacher in nearly all historical cells, and no-change persistence beats both neural arms across both historical and 2026 periods. Zeroing out the predicted code also lowers forecast error in most cells. Comparator design proves decisive: the teacher beats joint-channel patch attention in every cell yet loses to channel-independent patches in every cell, while expanding a boundary-constrained Ridge penalty grid eliminates all compact-teacher wins against linear Ridge. Formal econometric tests, Model Confidence Sets, directional tests, and three-seed ensembling confirm each finding. Held-out factor audits (Section~\ref{sec:factor-audit}) likewise find dense codes, negative alignment, weak cross-seed stability, negligible inventory correlation, and perturbation sign flips across refits.

Extending the evaluation to twelve external transfer markets and a larger dual-LSTM architecture (Section~\ref{sec:transfer}) shows that raw teacher advantages over direct training are largely artifacts of forecast amplitude. In twenty-two-session WTI, oversized direct predictions explain most of the raw recurrent gap, which reverses sign under amplitude matching. Across the twelve-market transfer basket, neither compact nor recurrent hindsight training survives validation shrinkage, and persistence remains undefeated on protected 2026 outcomes against both a pooled redesign and \texttt{Chronos-Bolt-Tiny}. A controlled synthetic experiment (Section~\ref{sec:snr-rolls}) reconciles these negative empirical outcomes with positive theoretical results for privileged learning. Hindsight supervision improves forecasting and factor recovery in a pure latent bottleneck at moderate or high predictability, yet it reverses into variance inflation at commodity-like signal levels and loses its signal whenever a parallel history branch absorbs predictable variance directly, even while target-conditioned reconstruction remains high across every regime. Section~\ref{sec:rolls} checks that restricting evaluation to unchanged-contract windows on the development commodities yields no reliable teacher advantage, and Section~\ref{sec:discussion} synthesizes mechanisms, diagnostic controls, and scope boundaries.

\section{Related Work}
\label{sec:related}

\subsection{Learning with Privileged Information and Hindsight-Guided Forecasting}
Learning using privileged information (LUPI) formalizes settings in which a training teacher accesses auxiliary variables unavailable to the deployed predictor \citep{vapnik2009privileged}, and \citet{lopezpaz2016distillation} connect LUPI with teacher--student knowledge distillation under generalized distillation. In sequential prediction, \citet{karlsson2022privileged} show that conditioning a training-time teacher on intermediate future time-series observations can improve sample efficiency in non-stationary linear-Gaussian dynamical systems through Rao--Blackwellization, linking privileged time-series estimation directly to distillation.

Several recent neural forecasting architectures apply this idea by feeding realized future targets into a training-only branch. In empirical finance, FactorVAE \citep{duan2022factorvae} trains a posterior encoder on future cross-sectional stock returns to guide a history-only prior predictor. Outside equities, Future-Guided Learning \citep{gunasekaran2025futureguided} pairs a retrospective future-analyzing model with a causal forecaster via predictive-coding discrepancy updates, reporting accuracy gains on EEG seizure prediction and nonlinear dynamical systems. Similarly, TimeKD \citep{liu2025timekd} uses ground-truth future observations as privileged prompts for a calibrated language-model teacher distilled into a causal multivariate student. Our study complements these proposals with a controlled stress test in low signal-to-noise commodity futures. Holding deployed architecture, capacity, inputs, and training budget fixed against a matched directly supervised model, we separate representation gains from implicit forecast-amplitude shrinkage and test whether issuing the teacher-trained latent code helps or hurts its own history branch.

\subsection{Amortized Inference, Unfolded Sparse Coding, and Financial Latent Factors}
Fast feed-forward approximation of optimization-defined sparse representations builds on sparse coding \citep{olshausen1997sparse} and online dictionary learning \citep{mairal2010online}. Predictive sparse decomposition \citep{kavukcuoglu2010psd} jointly trains a dictionary and an encoder to predict iteratively optimized sparse codes, while Learned ISTA \citep[LISTA;][]{gregor2010lista} unrolls proximal soft-thresholding updates into finite-depth learned layers whose linear convergence properties are established by \citet{chen2018unfolded}. In variational models, \citet{cremer2018suboptimality} separate approximation and amortization gaps in inference suboptimality. That distinction motivates iterative amortized inference \citep{marino2018iterative} and semi-amortized VAEs \citep{kim2018semiamortized}, which warm-start local refinement from an amortized encoder during training.

An important distinction separates reconstruction autoencoders from hindsight-supervised forecasters. Autoencoders observe the input $X$ at both training and test time, whereas in hindsight forecasting the target $Y$ is absent at deployment. Test-time iterative refinement against $Y$ is therefore impossible, and the irreducible conditional variance $\E\tr\Var(T\mid X)$, rather than encoder capacity alone, bounds encoder--teacher alignment. Our compact architecture retains fixed dictionary gradients and explicit soft thresholding instead of independently learned LISTA matrices so that its inner proximal problem admits exact convergence and optimality certificates. In empirical asset pricing, covariate-conditioned latent factor models such as Instrumented PCA \citep{kelly2019characteristics} and conditional autoencoder asset pricing models \citep{gu2021autoencoder}, building on broader machine-learning return-prediction benchmarks \citep{gu2020empirical}, extract economically interpretable cross-sectional risk factors. Our factor-validity audit tests whether sparse codes learned for single-commodity multi-horizon forecasting exhibit comparable stability and external economic grounding.

\subsection{Commodity Futures Predictability and Simple Benchmarks}
Out-of-sample forecasting of commodity prices faces demanding simple benchmarks. Real-time oil forecasting studies show that beating the no-change (persistence) benchmark depends heavily on price definition, horizon, vintage timing, and sample period \citep{baumeister2012realtime,alquist2013oil,baumeister2014art}, while \citet{gargano2014commodity} document modest, horizon- and regime-dependent predictability from macroeconomic and financial predictors across commodity indexes. This pattern parallels classic equity-premium findings, where complex regressions routinely fail to beat the historical mean \citep{welch2008comprehensive} unless disciplined by economically motivated shrinkage \citep{campbell2008predicting}. Accordingly, we benchmark every neural model against persistence, training-period drift \citep{hyndman2021fpp3}, and validation-selected shrinkage toward simple rules. From a commodity asset-pricing perspective, \citet{szymanowska2014anatomy} decompose commodity futures risk premia into spot and term-structure (basis) components, and \citet{bakshi2019commodity} identify market, carry, and momentum factors in the commodity cross section. Those decompositions explain why raw front-month quote jumps across contract rolls must be separated from fixed-contract return predictability.

\subsection{Evaluation of Neural Forecasters, Foundation Models, and Contract Rolls}
Empirical forecasting competitions and methodological reviews warn that complex machine-learning architectures frequently underperform simple statistical baselines unless regularized carefully and evaluated without data leakage, scale distortion, or weak comparators \citep{makridakis2018ml,hewamalage2023evaluation}. In transformer forecasting, \citet{zeng2023transformers} show that simple linear layers can outperform multivariate temporal self-attention, whereas PatchTST \citep{nie2023patchtst} demonstrates that temporal patching paired with channel-independent processing substantially improves accuracy. That exact architectural contrast drives a complete benchmark reversal in our development markets. Pretrained time-series foundation models such as Chronos \citep{ansari2024chronos} and its fast quantile-patching variant \texttt{Chronos-Bolt-Tiny} \citep{amazon2024chronosbolt} provide zero-shot neural comparators that we evaluate directly against persistence on withheld 2026 outcomes.

Multi-horizon comparison across overlapping rolling windows also requires dependence-aware statistical inference. We combine circular block resampling \citep{politis1992circular}, HAC covariance estimation \citep{newey1987hac}, pairwise Diebold--Mariano tests \citep{diebold1995comparing} with finite-sample Harvey--Leybourne--Newbold corrections \citep{harvey1997testing}, and rolling-window conditional predictive ability framing \citep{giacomini2006conditional}. For nested and multiple-model comparisons, we add Clark--West adjustments \citep{clark2007nested}, Model Confidence Sets \citep{hansen2011mcs}, nonparametric directional tests \citep{pesaran1992nonparametric}, and Holm familywise error control \citep{holm1979multiple}. Finally, the futures-market literature shows that splicing successive delivery contracts introduces price discontinuities that distort time-series models \citep{ma1992rolling,maples2022discontinuity}. We check sensitivity to unchanged-contract windows on our three development markets and refer to our companion study \citep{gupta2026rolls} for a dedicated seventeen-market analysis of how contract rolls alter persistence and term-structure benchmarks.

\section{Problem Formulation and Mathematical Analysis}
\label{sec:method}

\begin{figure}[tbp]
\centering
\includegraphics[width=0.94\linewidth]{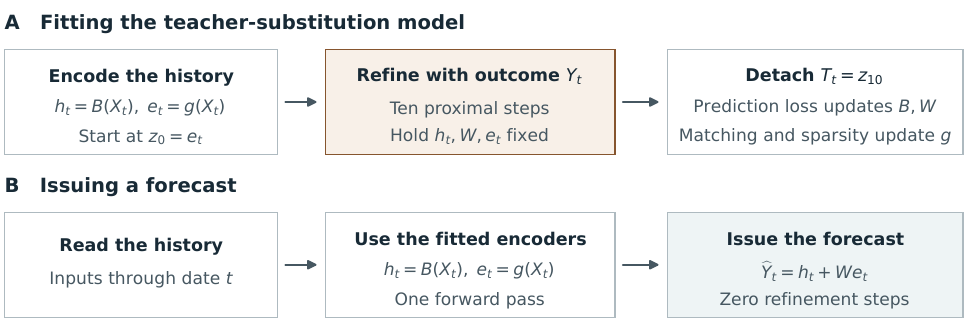}
\caption{Training versus deployment pathways in the compact hindsight-supervised model. During training, realized multi-horizon changes $Y_t$ enter the ten-step proximal refinement solver to form a stop-gradient teacher code $\bar{T}_t$. At forecast issue time, both branches read only the observed history $X_t$ in a single forward pass.}
\label{fig:teacher-paths}
\end{figure}

Let $X_t$ denote the 60-session multivariate history available immediately after the close of session $t$, and let $Y_t \in \R^H$ ($H=3$) denote the future scaled price changes over $q \in \{1, 5, 22\}$ observed sessions. A hindsight-supervised sparse latent forecaster consists of three modules: a history branch $B$, an amortized encoder $g$, and a decoder $D$. From history alone, the model produces context $h_t = B(X_t)$ and latent code $e_t = g(X_t) \in \R^m$ ($m=16$), and issues the deployable forecast
\begin{equation}
  \widehat{Y}_t = D(h_t, e_t).
  \label{eq:deployed}
\end{equation}
During training only, an iterative teacher observes $Y_t$ and computes a refined code $T_t \in \R^m$ that reduces reconstruction error while staying anchored to $e_t$. At deployment, $Y_t$, the inner optimizer, and $T_t$ play no role (Figure~\ref{fig:teacher-paths}).

\subsection{Compact Linear-Dictionary Model and Training Objectives}
In our primary compact specification, $h_t \in \R^3$ is itself a multi-horizon forecast and the decoder is linear in the latent code,
\begin{equation}
  f_t = D(h_t, e_t) = h_t + W e_t, \qquad W \in \R^{3 \times 16}.
  \label{eq:linear-decoder}
\end{equation}
Thus the latent branch $W e_t$ competes directly against an additive history branch $h_t$ built on identical inputs. Both $B$ and $g$ divide the 60-session history into 12 nonoverlapping five-session patches, summarizing each patch by the mean and final value of each of the 10 input channels (240 features), followed by independent 16-unit $\tanh$ hidden layers and linear heads of widths 3 and 16. The encoder output applies elementwise soft thresholding at $0.06$. Together with $W$, the compact network contains 8,083 trainable parameters.

For a training example with frozen parameters $(h_t, e_t, W)$, the teacher minimizes the composite convex energy
\begin{equation}
  E_t(z) = \frac{1}{2}\lVert Y_t - h_t - W z \rVert_2^2
         + \lambda \lVert z \rVert_1
         + \frac{\mu}{2}\lVert z - e_t \rVert_2^2,
  \qquad \lambda = 0.04,\quad \mu = 0.1.
  \label{eq:energy}
\end{equation}
Starting from $z_0 = e_t$, the solver executes $K=10$ proximal-gradient (ISTA) iterations:
\begin{align}
  u_k &= W^\top(h_t + W z_k - Y_t) + \mu(z_k - e_t), \nonumber\\
  z_{k+1} &= S_{\alpha\lambda}(z_k - \alpha u_k),
  \qquad \alpha = (\lVert W \rVert_F^2 + \mu)^{-1},
  \qquad T_t = z_{10},
  \label{eq:ista}
\end{align}
where $S_a(v)_j = \operatorname{sign}(v_j)\max(|v_j|-a, 0)$. Every empirical calculation using a refined code uses the finite iterate $T_t = z_{10}$; we distinguish $T_t$ explicitly from the exact minimizer $z_t^\star = \arg\min_z E_t(z)$.

Let $\bar{T}_t = \operatorname{stopgrad}(T_t)$. Defining per-example forecast MSE $P_t(z) = \frac{1}{3}\lVert Y_t - h_t - Wz \rVert_2^2$, encoder-matching MSE $M_t = \frac{1}{16}\lVert e_t - \bar{T}_t \rVert_2^2$, and encoder sparsity penalty $A_t = \frac{1}{16}\lVert e_t \rVert_1$, we compare three matched training losses minimized over minibatch means:
\begin{align}
  \mathcal{L}_{\rm direct}       &= P_t(e_t) + \gamma A_t, \label{eq:loss-direct}\\
  \mathcal{L}_{\rm substitution} &= P_t(\bar{T}_t) + \beta M_t + \gamma A_t, \label{eq:loss-sub}\\
  \mathcal{L}_{\rm auxiliary}    &= P_t(e_t) + \beta M_t + \gamma A_t, \label{eq:loss-aux}
\end{align}
with $\gamma = 0.005$ throughout and $\beta = 1$ as default (sweeping $\beta \in \{0, 0.1, 1, 10\}$ for the auxiliary control). With $\mathcal{L}_{\rm direct}$, forecast gradients update $B$, $W$, and $g$ directly through $h_t + W e_t$. By contrast, the substitution loss $\mathcal{L}_{\rm substitution}$ (the SLFF teacher rule) updates $B$ and $W$ from reconstruction gradients evaluated at $\bar{T}_t$, while $g$ learns exclusively by matching $\bar{T}_t$ subject to the sparsity penalty. In the auxiliary variant $\mathcal{L}_{\rm auxiliary}$, the encoder retains the direct forecast gradient while also receiving the teacher-matching target. As a negative control on $\mathcal{L}_{\rm auxiliary}$ ($\beta=1$), we replace each example's teacher displacement $T_i - e_i$ by a cyclically shifted example's displacement $T_j - e_j$ within the same minibatch, preserving the displacement distribution while breaking its pairing with $X_i$.

\subsection{Nonlinear Recurrent Specifications}
To test whether nonlinear context--code interaction alters the picture, we also evaluate a matched pair of larger recurrent models (421,075 parameters each). Two separate two-layer LSTMs with 128 hidden units process the 60-session input sequence to form context $h_t$ and encoder code $e_t \in \R^{16}$; a nonlinear ReLU MLP decoder $D(h, z)$ with hidden widths 64 and 32 outputs three standardized log-price changes (normalized by training-period RMS log change per horizon). For a single example, the recurrent inner objective is
\begin{equation}
  F_t^{\rm rec}(z) = \frac{1}{3}\lVert Y_t - D(h_t, z)\rVert_2^2
                   + 10^{-4}\lVert z \rVert_1
                   + 0.1\lVert z - e_t \rVert_2^2,
  \label{eq:rec-inner}
\end{equation}
taking 10 proximal steps of fixed step size $0.01$ from $z_0 = e_t$. The outer substitution loss is $\frac{1}{3}\lVert Y_t - D(h_t, \bar{T}_t)\rVert_2^2 + 5\lVert e_t - \bar{T}_t \rVert_2^2$ (summing the 16 coordinate errors), while direct training minimizes $\frac{1}{3}\lVert Y_t - D(h_t, e_t)\rVert_2^2$. Our main recurrent study uses nonzero Xavier output initialization (gain 0.5), Adam at $10^{-3}$, batch size 128, gradient-norm clipping at 1, and 12--36 epochs (patience 8) across three seeds on 2021, 2023, and 2025, alongside an epoch-zero eligibility check. We also record two secondary recurrent sensitivities: a compact 16-unit dual-LSTM pair (9,843 parameters, backtracking line search) and a short-budget (4-epoch, zero-initialized residual head, one-seed) 128-unit pair.

\subsection{Exact Analytical Results}
We establish three exact properties that govern interpretation of solver accuracy, encoder--teacher alignment, and code interventions.

\begin{proposition}[Linear Convergence and Computable Optimality Certificate]
\label{prop:solver}
For fixed $(h_t, e_t, W)$ and $\mu > 0$, the inner energy $E_t(z)$ in \eqref{eq:energy} is $\mu$-strongly convex with a unique minimizer $z_t^\star$, and its smooth part has gradient Lipschitz constant $L = \lVert W \rVert_{\op}^2 + \mu$. Since $\lVert W \rVert_{\op} \le \lVert W \rVert_F$, the step size $\alpha = (\lVert W \rVert_F^2 + \mu)^{-1}$ satisfies $0 < \alpha \le 1/L$, and the iterates \eqref{eq:ista} obey
\begin{equation}
  \lVert z_K - z_t^\star \rVert_2 \le (1 - \alpha \mu)^K \lVert e_t - z_t^\star \rVert_2.
  \label{eq:contraction}
\end{equation}
Moreover, for any $z \in \R^m$, let $u(z) = W^\top(h_t + Wz - Y_t) + \mu(z - e_t)$ and let $g_{\min}(z) \in \partial E_t(z)$ be the minimum-norm subgradient with entries
\[
  g_{\min}(z)_j =
  \begin{cases}
    u(z)_j + \lambda\operatorname{sign}(z_j), & z_j \ne 0, \\
    \operatorname{sign}(u(z)_j)\max(|u(z)_j| - \lambda,\, 0), & z_j = 0.
  \end{cases}
\]
Then the suboptimality gap satisfies the computable certificate
\begin{equation}
  0 \le E_t(z) - E_t(z_t^\star) \le \frac{\lVert g_{\min}(z) \rVert_2^2}{2\mu}.
  \label{eq:gap-cert}
\end{equation}
\end{proposition}
\begin{proof}
The smooth part $\frac{1}{2}\lVert Y_t - h_t - Wz\rVert_2^2 + \frac{\mu}{2}\lVert z - e_t\rVert_2^2$ has constant Hessian $W^\top W + \mu I$, whose eigenvalues lie in $[\mu, L]$. For $0 < \alpha \le 1/L$, the gradient map $z \mapsto z - \alpha u(z)$ is $(1-\alpha\mu)$-contractive in $\ell_2$. Because proximal soft thresholding $S_{\alpha\lambda}$ is nonexpansive and $z_t^\star$ is its fixed point, composing the two maps yields \eqref{eq:contraction}. For \eqref{eq:gap-cert}, $\mu$-strong convexity implies $E_t(v) \ge E_t(z) + g^\top(v-z) + \frac{\mu}{2}\lVert v-z\rVert_2^2$ for all $v \in \R^m$ and any $g \in \partial E_t(z)$. Minimizing the quadratic right-hand side over $v$ gives $E_t(z_t^\star) \ge E_t(z) - \lVert g \rVert_2^2/(2\mu)$; choosing $g = g_{\min}(z)$ tightens the bound.
\end{proof}

\begin{remark}
Proposition~\ref{prop:solver} certifies numerical optimality of the compact linear-dictionary teacher alone. For the nonlinear ReLU recurrent decoder \eqref{eq:rec-inner}, the inner energy is nonconvex and neither \eqref{eq:contraction} nor \eqref{eq:gap-cert} applies.
\end{remark}

\begin{proposition}[Conditional-Variance Floor and Alignment Ambiguity]
\label{prop:alignment}
Fix any fitted teacher $T = T(X, Y)$ with finite second moments and any history-only encoder $a(X)$. Then:
\begin{enumerate}
  \item \emph{Irreducible floor:} By orthogonality of the conditional-mean residual,
  \begin{equation}
    \E\lVert T - a(X) \rVert_2^2
      = \E\tr\Var(T \mid X)
      + \E\lVert \E[T \mid X] - a(X) \rVert_2^2.
    \label{eq:cond-var}
  \end{equation}
  \item \emph{Alignment without forecast change (exact orthogonal-dictionary fixed point):} Suppose $m = H$, $W^\top W = I$, $h = 0$, $\lambda = 0$, and $U = W^\top Y$, so the exact teacher is $T = (U + \mu e)/(1 + \mu)$. If $e$ minimizes squared matching error over a closed linear space of history functions with orthogonal projection $P$, then at every joint fixed point $e = PT$ (with $Pe = e$), we have
  \begin{equation}
    e = P U \quad\text{for every }\mu > 0,
    \qquad\text{while}\qquad
    T - e = \frac{U - P U}{1 + \mu}.
    \label{eq:fixed-point}
  \end{equation}
  Thus increasing $\mu$ shrinks $\E\lVert T - e \rVert_2^2$ toward zero as $(1+\mu)^{-2}$ while leaving the issued forecast $We = WPU$ identically unchanged.
  \item \emph{Decoder null-space and Lipschitz risk bound:} For any $L_D$-Lipschitz decoder $D(h,\cdot)$ and risk $R(a) = \{H^{-1}\E\lVert Y - D(h, a)\rVert_2^2\}^{1/2}$,
  \begin{equation}
    |R(e) - R(T)|
      \le \left\{\frac{\E\lVert D(h,e) - D(h,T)\rVert_2^2}{H}\right\}^{1/2}
      \le L_D \left\{\frac{\E\lVert e - T \rVert_2^2}{H}\right\}^{1/2}.
    \label{eq:risk-bound}
  \end{equation}
  In the compact model ($W \in \R^{3\times 16}$), $\dim\ker(W) \ge 13$: code discrepancies inside $\ker(W)$ inflate matching loss without altering any forecast output.
\end{enumerate}
\end{proposition}
\begin{proof}
Part~(1) follows from $\E[(T - \E[T\mid X])^\top(\E[T\mid X] - a(X))] = 0$. For Part~(2), substituting $T = (U+\mu e)/(1+\mu)$ into $e = PT$ gives $(1+\mu)e = PU + \mu Pe = PU + \mu e$, so $e = PU$ independent of $\mu$, and $T - e = (U - e)/(1+\mu)$. Part~(3) applies the reverse triangle inequality in $L^2$ to $Y - D(h,e)$ and $Y - D(h,T)$.
\end{proof}

\begin{proposition}[Exact MSE Decomposition of an Issued Correction]
\label{prop:mse-decomp}
For any scalar target change $Y$, base forecast $H$ (either the frozen history branch $h_t$ or a simple benchmark $b_t$), and additive correction $C$ (either $W e_t$ or $f_t - b_t$) on a common set of dates,
\begin{equation}
  \mse(H) - \mse(H + C) = 2\,\overline{(Y - H)C} - \overline{C^2}.
  \label{eq:mse-decomp}
\end{equation}
\end{proposition}
\begin{proof}
Expand $(Y - H - C)^2 = (Y - H)^2 - 2(Y - H)C + C^2$ and average over common dates (and seeds).
\end{proof}

Proposition~\ref{prop:mse-decomp} explains why a neural correction can correlate positively with benchmark residuals ($\overline{(Y-H)C} > 0$) and still degrade RMSE whenever its squared amplitude $\overline{C^2}$ exceeds twice that covariance, a pattern we observe across all fifteen futures markets.

\section{Data, Experimental Design, and Inference Protocol}
\label{sec:design}

\subsection{Public Market Histories and Exposure-Time Macro Inputs}
All empirical results rely on frozen, publicly accessible records verified by SHA-256 and upstream Git blob hashes. The three development markets are daily native-unit \texttt{Close} prices for COMEX copper (\texttt{HG=F}, USD/lb), NYMEX WTI crude oil (\texttt{CL=F}, USD/bbl), and COMEX gold (\texttt{GC=F}, USD/oz) from Tommaso Zeri's public Yahoo Finance futures archive \citep{zeri2026commodities}. These records span January 2007--December 2025 (4,782 copper and 4,781 WTI and gold closes), plus an extended snapshot of 204 sessions per market through 23 October 2026. The twelve external transfer series comprise all remaining commodity futures in the same pinned archive \citep{zeri2026commodities} (silver, Brent crude, gasoline, heating oil, natural gas, corn, wheat, soybeans, cocoa, coffee, sugar, and live cattle), totaling 57,153 closes through December 2025 and 59,601 through 23 October 2026.

Four lagged macroeconomic channels come from Federal Reserve H.15 two- and ten-year Treasury yields (\texttt{DGS2}, \texttt{DGS10}) and the H.10 USD/EUR exchange rate (\texttt{DEXUSEU}) \citep{fed2026h15,fed2026h10}. We transform these into 7-calendar-day changes in both yields, the $10\text{y}-2\text{y}$ yield slope, and the 7-day log change in USD/EUR. Yield observations enter the as-of calendar 7 calendar days after observation and exchange rates after 10 days, and models read the calendar as of the day before the focal session. Because these are frozen November 2026 extracts rather than point-in-time vintages, the conservative publication lags prevent early use of scheduled releases without reversing subsequent historical revisions.

For held-out factor audits, we collect external series excluded from all forecasting models: weekly U.S.\ commercial crude oil stocks excluding SPR (EIA \texttt{WCESTUS1}) \citep{eia2026crude}, 151 regular FOMC statement dates over 2007--2025 \citep{fed2026fomc}, and Cboe implied-volatility indices \texttt{OVX} and \texttt{GVZ} \citep{cboe2026vol}. To test sensitivity to unchanged-contract forecast windows, we add a three-market contract-identified probe from \texttt{pysystemtrade} \citep{carver2026pysystemtrade} containing daily timestamped \texttt{PRICE} and \texttt{PRICE\_CONTRACT} records for copper, gold, and December-delivery winter WTI over January 2004--March 2024 (5,136 copper, 5,092 gold, and 5,114 winter-WTI weekday observations).

\paragraph{Front-month quote caveat.}
The fifteen Yahoo Finance series are vendor-assembled front-month proxies lacking daily delivery-contract identifiers. Consequently, a price difference $P_{t+q} - P_t$ measures the change in the published quote and can span a contract roll, rather than the return on a fixed contract or a rolled trading position. Section~\ref{sec:rolls} checks sensitivity to unchanged-contract windows on the three development markets, while our companion study \citep{gupta2026rolls} examines active-quote versus fixed-contract benchmarks across seventeen separate contract-identified markets.

\subsection{Target Scaling, Ten-Channel Inputs, and Purged Splits}
Let $P_t$ be the focal market close on its own observed weekday calendar (missing closes are never forward-filled) and $s_t^{(k)} = [k^{-1}\sum_{j=0}^{k-1}(\Delta P_{t-j})^2]^{1/2}$ be the trailing $k$-session RMS price change. For $q \in \{1, 5, 22\}$, the compact model trains on horizon-normalized price changes and inverts predictions to native price units for scoring:
\begin{equation}
  Y_{t,q} = \frac{P_{t+q} - P_t}{s_t^{(20)}\sqrt{q}},
  \qquad
  \widehat{P}_{t+q\mid t} = P_t + s_t^{(20)}\sqrt{q}\,\widehat{Y}_{t,q}.
  \label{eq:target-scale}
\end{equation}
Additive price changes handle the negative WTI close of 20 April 2020 \citep{cftc2020wti} without modification. The recurrent models require strictly positive prices for log-change targets, which drops four WTI validation origins in 2021 and four WTI training origins in each of 2023 and 2025; no test origins are dropped.

Each 60-session input window contains 10 channels. Four own-market channels capture standardized 1-, 5-, and 20-session changes ($\Delta P_u/s_{u-1}^{(20)}$ and its multi-session counterparts) together with the volatility ratio $s_u^{(20)}/s_u^{(60)}$. Two strictly prior-date peer-market channels provide standardized changes from the other two development markets in development fits, or from copper and gold in all twelve transfer markets, while the remaining four channels carry the lagged macroeconomic series. All channel standardization, clipping ($\pm 8\sigma$), and imputation use training origins only; outcomes are never clipped.

For each odd historical test year $y \in \{2013, 2015, 2017, 2019, 2021, 2023, 2025\}$, training spans $y-7$ through $y-2$, validation uses $y-1$, and testing uses $y$. Strict target-date purging ensures that the 22-session realization falls entirely inside its own partition, and all three horizons share identical origin calendars (Table~\ref{tab:design-splits} in Appendix~\ref{app:tables}: 1,608 copper and gold origins and 1,607 WTI origins per horizon). A separate retrospective 2026 period trains on 2019--2024, validates on 2025, and scores 152 origins per market from 17 February through 23 September 2026 (outcomes through 23 October 2026). Compact networks pair seeds $\{11, 29, 47\}$ with identical initial weights, minibatch order, and AdamW optimization ($\text{lr}=0.002$, weight decay $0.001$, batch 256, gradient clip 2, max 12 epochs, patience 3), selecting checkpoints by deployed validation MSE.

\subsection{Comparators and Statistical Inference}
On the development markets, we compare the compact teacher against matched direct training, persistence ($P_t$) \citep{hyndman2021fpp3}, linear ridge on the 240 patch summaries, histogram gradient boosting, a 3,811-parameter joint-channel patch attention model, and a 3,091-parameter channel-independent PatchTST-style model \citep{nie2023patchtst} trained across pooled univariate series. On the twelve transfer markets (locked in \texttt{breadth/PROTOCOL.md} prior to fitting), we score against persistence, full-training drift, 252-increment recent drift, univariate ridge AR, and a validation-selected simple menu choosing among those four rules per market, fold, and horizon.

\paragraph{Estimand and dependence-aware inference.}
For model $m$ on date $t$ across $R_m$ seeds, we define date-level squared loss $L_{m,t} = R_m^{-1}\sum_{r=1}^{R_m} e_{m,t,r}^2$, which measures expected single-seed risk. Pooled RMSE is $R_m = \sqrt{\overline{L}_m}$, and percentage gain is $G_{m,b} = 100(1 - R_m/R_b)$ (positive values favor $m$). Across the twelve-market transfer basket, equal-cell geometric aggregation prevents high-price or high-volatility series from dominating:
\begin{equation}
  G_{m,b}^{\rm basket} = 100\left[1 - \exp\!\left\{C^{-1}\sum_{c=1}^C \log\!\left(\frac{R_{m,c}}{R_{b,c}}\right)\right\}\right].
  \label{eq:basket-agg}
\end{equation}
Confidence intervals use circular moving-block bootstrap resampling \citep{politis1992circular} within each test fold and contiguous calendar segment (block length $\max(20, q)$ for development markets; synchronized 22-session blocks with 44- and 66-session sensitivities for baskets). Multiplicity across comparator families is controlled via Holm adjustment \citep{holm1979multiple}, supplemented by pairwise Diebold--Mariano and HAC variance checks \citep{diebold1995comparing,newey1987hac}. All intervals evaluate rolling-window forecasting methods conditional on the fitted models and observed test periods \citep[cf.][]{giacomini2006conditional}.

\paragraph{Expanded econometric inference and seed-ensemble decomposition.}
Because standard mean-squared-error differentials can be undersized when comparing nested models under a zero-predictability null, we supplement circular-block bootstrap intervals with five standard forecasting-econometrics diagnostics across the archived prediction ledgers. For nested comparisons against persistence and against the code-zeroed restriction $e_t=0$, we compute one-sided \citet{clark2007nested} (CW) MSPE-adjusted tests using Bartlett HAC variance at both horizon bandwidth $h$ and fixed 20-session bandwidth. For non-nested model pairs, we report two-sided \citet{harvey1997testing} (HLN) finite-sample adjusted Diebold--Mariano tests, and we compare all competing models jointly using \citet{hansen2011mcs} Model Confidence Sets ($T_{\max}$ statistic, 4,999 synchronized circular-block resamples, $\alpha \in \{0.10, 0.05\}$). On non-overlapping one-session moves, we evaluate directional skill via \citet{pesaran1992nonparametric} (PT) nonparametric tests alongside Matthews correlation coefficients (MCC). Finally, we apply an exact variance decomposition comparing 3-seed ensemble risk $\E[(\bar{f}_t - Y_t)^2]$ against expected single-seed risk $\E[R^{-1}\sum_r (f_{t,r} - Y_t)^2]$ to verify whether averaging across random initializations alters any empirical conclusion.

\section{Development-Market Results, Code Interventions, and Factor Validity}
\label{sec:dev-results}

\subsection{Hindsight Reconstruction versus Deployed Forecast Accuracy}
Revealing the realized target vector $Y_t$ to the fitted compact teacher lowers reconstruction error substantially. Across all nine historical market--horizon cells, replacing the deployed encoder code $e_t$ with the ten-step target-conditioned code $T_t$ inside the same frozen network reduces RMSE by 67.6--74.8\% (Figure~\ref{fig:hindsight-forecast}A and Table~\ref{tab:solver-audit} in Appendix~\ref{app:solver}). For one-session copper, RMSE falls from 0.0643 to 0.0195 USD/lb. Applying the optimality certificate of Proposition~\ref{prop:solver} across all 63 historical fits shows that ten ISTA steps bring mean inner energy within 1.22--1.47\% of the convex optimum (and within 0.70--0.83\% of the 100-step value). The teacher therefore solves its assigned reconstruction problem accurately.

\begin{figure}[tbp]
\centering
\includegraphics[width=\linewidth]{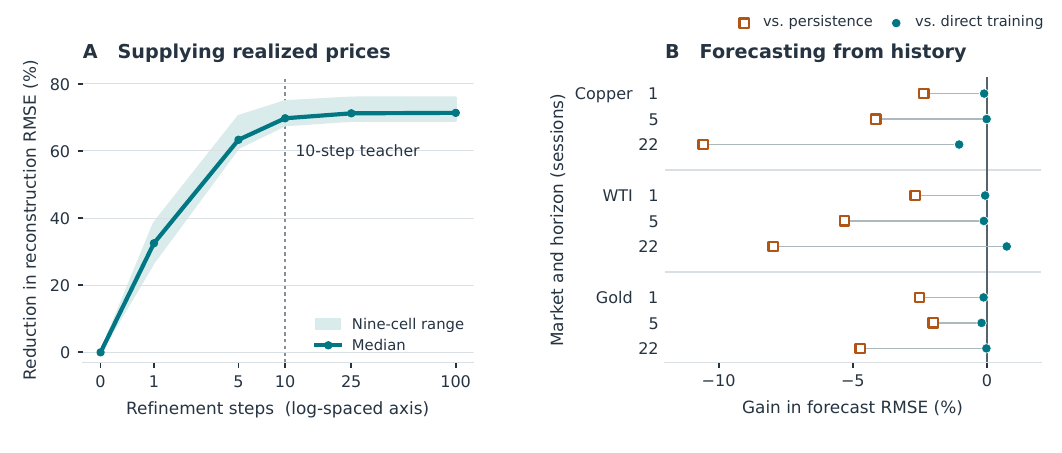}
\caption{Hindsight reconstruction versus deployed forecast performance in the compact development-market study (seven historical test years, three seeds). \textbf{A:} Percentage reduction in reconstruction RMSE relative to step zero ($e_t$) once all three realized changes enter the proximal solver (line: median across 9 cells; band: min--max range). \textbf{B:} Deployed forecast RMSE reduction relative to matched direct training and persistence across all nine market--horizon cells.}
\label{fig:hindsight-forecast}
\end{figure}

\begin{figure}[tbp]
\centering
\includegraphics[width=0.94\linewidth]{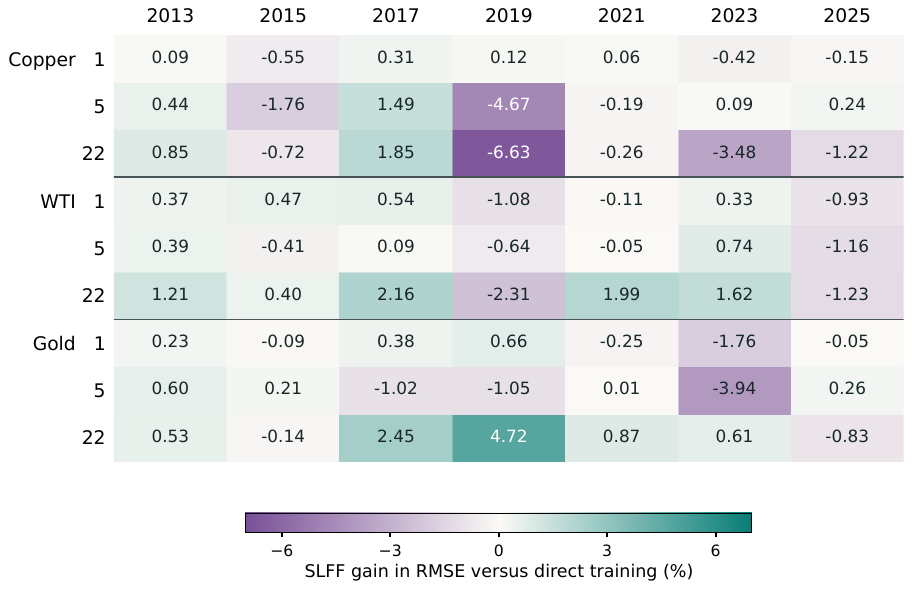}
\caption{Year-by-year percentage RMSE gain of the compact teacher relative to matched direct training across the seven historical test folds (rows within each market correspond to 1-, 5-, and 22-session horizons).}
\label{fig:forecast-years}
\end{figure}

At forecast issue time, however, that reconstruction gain does not carry over (Table~\ref{tab:development-compact} and Figure~\ref{fig:hindsight-forecast}B). Across the seven historical test years, the matched directly trained network achieves lower pooled RMSE in eight of nine market--horizon comparisons, including all six one- and five-session cells. The lone exception is 22-session WTI, where the teacher lowers RMSE by 0.73\% (95\% interval $[-0.04, 1.48]\%$, Holm $p = 0.5724$). All nine pointwise 95\% intervals contain zero, and persistence outperforms both networks in all nine cells. Teacher excess RMSE over persistence ranges from 2.01\% in 5-session gold to 10.58\% in 22-session copper, with five cells surviving Holm adjustment. Single-seed average one-session directional accuracies of the compact teacher on nonzero moves remain near chance: 50.2\% in copper, 51.8\% in WTI, and 50.6\% in gold. Annual results also show why pooled dollar-squared errors can diverge from winning-year counts (Figure~\ref{fig:forecast-years}). In 22-session gold, the teacher wins five of seven individual years (up to +4.72\% in 2019), yet its pooled RMSE is 0.03\% higher because of larger dollar errors in high-volatility years. Rescoring the same historical predictions in log-price units leaves all six 1- and 5-session comparisons favoring direct training.

In the retrospective 2026 period (152 origins per market), six of nine point estimates favor the teacher over matched direct training (Table~\ref{tab:development-compact}). For five-session gold, the teacher lowers RMSE from 187.78 to 184.81 USD/oz (+1.59\%, 95\% interval $[0.58, 2.93]\%$). The centered paired block-bootstrap test produces 286 exceedances in 999,999 draws (nine-test Holm $p = 0.0026$), whereas a delta-method test on the RMSE ratio using Newey--West HAC standard errors \citep{newey1987hac} at the same bandwidth yields Holm-adjusted $p = 0.091$ on this short 7.6-block window. Even in this cell, however, persistence scores 175.62 USD/oz; the teacher remains 5.23\% worse than persistence here and trails persistence across all nine 2026 cells by 2.20--48.71\%.

\begin{table}[tbp]
\centering
\caption{Compact teacher versus matched direct supervision and persistence on the three development markets. Historical columns pool seven odd test years (2013--2025; 1,608 copper/gold and 1,607 WTI origins per horizon). Later columns cover 152 origins per market (17 February--23 September 2026). Gains are $100(1 - \rmse_{\rm teacher}/\rmse_{\rm ref})$; positive values favor the teacher. Native units are USD/lb (copper), USD/bbl (WTI), and USD/oz (gold). Historical intervals and Holm-adjusted $p$-values use 4,999 paired circular-block bootstrap draws; 2026 high-resolution inference uses 999,999 draws.}
\label{tab:development-compact}
\begingroup\footnotesize\setlength{\tabcolsep}{3.5pt}
\begin{tabular}{llrrrrrrrr}
\toprule
 & & \multicolumn{5}{c}{Historical (2013--2025)} & \multicolumn{3}{c}{Later (2026)} \\
\cmidrule(lr){3-7}\cmidrule(lr){8-10}
Market & $q$ & Persist. & Direct & Teach. & vs.\ Dir.\ (\%) & vs.\ Pers.\ (\%) & vs.\ Dir.\ (\%) & 95\% CI & vs.\ Pers.\ (\%) \\
\midrule
Copper & 1  & 0.0628 & 0.0642 & 0.0643 & $-0.11$ & $-2.35$ & $-0.21$ & $[-1.14,\,0.72]$ & $-2.20$ \\
       & 5  & 0.1379 & 0.1436 & 0.1436 & $-0.02$ & $-4.14$ & $+0.63$ & $[-0.99,\,2.67]$ & $-7.75$ \\
       & 22 & 0.2449 & 0.2680 & 0.2708 & $-1.04$ & $-10.58$ & $-0.04$ & $[-3.67,\,4.42]$ & $-30.08$ \\
\addlinespace[2pt]
WTI    & 1  & 1.33   & 1.36   & 1.37   & $-0.07$ & $-2.69$ & $-0.47$ & $[-0.95,\,-0.03]$ & $-4.42$ \\
       & 5  & 2.81   & 2.96   & 2.96   & $-0.12$ & $-5.32$ & $+0.11$ & $[-1.03,\,1.00]$ & $-13.73$ \\
       & 22 & 5.41   & 5.88   & 5.84   & $+0.73$ & $-7.98$ & $+0.29$ & $[-0.68,\,1.48]$ & $-48.71$ \\
\addlinespace[2pt]
Gold   & 1  & 22.30  & 22.83  & 22.86  & $-0.13$ & $-2.53$ & $+0.40$ & $[-0.11,\,1.07]$ & $-3.82$ \\
       & 5  & 47.96  & 48.83  & 48.93  & $-0.21$ & $-2.01$ & $+1.59$ & $[0.58,\,2.93]$  & $-5.23$ \\
       & 22 & 100.72 & 105.46 & 105.49 & $-0.03$ & $-4.73$ & $+1.93$ & $[-0.31,\,3.42]$ & $-15.48$ \\
\bottomrule
\end{tabular}
\endgroup
\end{table}

\subsection{Benchmark-Selection Sensitivity and Regularization Audit}
\label{sec:benchmark-reversal}
Comparing the compact teacher against competing neural and linear references reveals strong sensitivity to baseline specification (Table~\ref{tab:benchmarks-reversal}; native-unit RMSEs appear in Table~\ref{tab:all-errors} of Appendix~\ref{app:tables}). The compact teacher beats the 3,811-parameter joint-channel patch attention model in all nine historical cells (+0.29\% to +7.33\%), yet loses to the 3,091-parameter channel-independent PatchTST-style model in all nine cells ($-8.49\%$ to $-0.04\%$; Holm $p = 0.0072$ for 22-session gold). Because the two patch comparators differ simultaneously in channel independence, cross-market training pooling, and input set, the reversal cannot be attributed to channel independence alone. Still, it shows that benchmarking only against a weak multivariate attention model can produce an apparent gain that vanishes under matched direct training or a channel-independent comparator.

\begin{table}[tbp]
\centering
\small
\caption{Sensitivity of the historical development-market ranking to the choice of benchmark architecture (nine market--horizon cells, 2013--2025). A win denotes lower pooled native-unit RMSE for the compact teacher. Adjusted counts apply nine-cell Holm correction at $p<0.05$ within each comparator family. Note the complete reversal between joint-channel patch attention (9/9 wins) and channel-independent patches (0/9 wins).}
\label{tab:benchmarks-reversal}
\begin{tabular}{lrrrr}
\toprule
Reference model & Gain range (\%) & Wins/9 & Adj.\ wins & Adj.\ losses \\
\midrule
Persistence & $[-10.58,\,-2.01]$ & 0 & 0 & 5 \\
Ridge (initial grid) & $[-1.29,\,+3.57]$ & 4 & 0 & 1 \\
Histogram gradient boosting & $[-8.75,\,+4.59]$ & 2 & 0 & 3 \\
Joint-channel patch attention & $[+0.29,\,+7.33]$ & 9 & 1 & 0 \\
Channel-independent patches (PatchTST-style) & $[-8.49,\,-0.04]$ & 0 & 0 & 1 \\
Matched direct supervision & $[-1.04,\,+0.73]$ & 1 & 0 & 0 \\
\bottomrule
\end{tabular}
\end{table}

\paragraph{Linear baseline regularization sensitivity.}
A second benchmark hazard arises when linear baselines use an overly narrow regularization grid. On a standard three-point Ridge penalty grid $\{0.01, 0.1, 1.0\}$, validation selects the upper boundary $1.0$ in 20 of 21 development folds for 240-feature Ridge and in 125 of 252 external transfer cells for univariate AR-Ridge, indicating boundary constraint. Expanding the penalty grid to $\{0.01, 0.1, 1, 10, 100, 1000, 10^4\}$ on the same purged splits resolves that under-regularization cleanly (Figure~\ref{fig:ridge-audit} and Table~\ref{tab:ridge-audit} in Appendix~\ref{app:econometrics}). On the development panel, the expanded grid lowers Ridge RMSE in all nine cells by +1.08\% to +7.00\%, selecting $\lambda_{\rm ridge} \ge 10$ in 16 of 21 folds and $\lambda_{\rm ridge} = 10^4$ in 10 of 21 folds. Expanded Ridge trims its excess error over persistence to 0.36--1.54\% in eight of nine cells and eliminates all four compact-teacher wins against Ridge (from 4/9 down to 0/9; the teacher trails expanded Ridge by $-0.66\%$ to $-8.90\%$, with seven of nine HLN tests at $p < 0.05$). By contrast, expanding univariate AR-Ridge on the twelve external transfer markets shifts its 252-cell aggregate RMSE by only +0.005\% ($[-0.009, +0.020]\%$, $p = 0.498$) and shifts the validation-selected simple menu by +0.0003\% ($p = 0.854$). The low-dimensional external simple menu is therefore insensitive to the penalty ceiling, whereas high-dimensional development Ridge depends heavily on regularization range.

\begin{figure}[tbp]
\centering
\includegraphics[width=\linewidth]{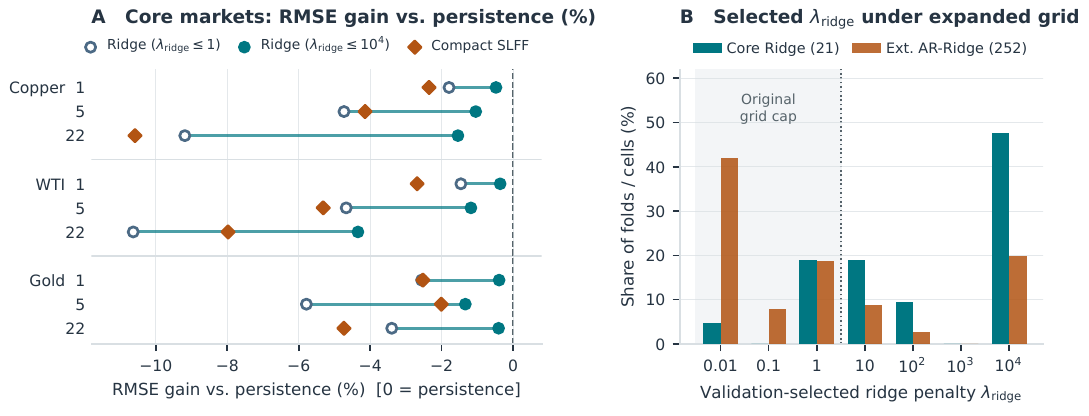}
\caption{Ridge regularization boundary-saturation audit. Expanding the penalty grid from $\{0.01, 0.1, 1.0\}$ (saturated in 20/21 core folds) to $\{0.01, \dots, 10^4\}$ improves development Ridge in all 9/9 cells ($+1.08\%$ to $+7.00\%$) and eliminates all four apparent compact teacher wins against Ridge (4/9 $\to$ 0/9), while external 12-market univariate AR-Ridge changes by $+0.005\%$.}
\label{fig:ridge-audit}
\end{figure}

\paragraph{Econometric inference suite, Model Confidence Sets, and 3-seed ensembling.}
Formal forecasting-econometrics tests across the archived prediction ledgers reinforce every bootstrap finding (Figure~\ref{fig:econ-summary} and Table~\ref{tab:econ-dev-suite} in Appendix~\ref{app:econometrics}). Under Clark--West nested tests, comparing the compact teacher against nested persistence produces zero Holm-significant historical cells ($p_{\rm CW,Holm} \ge 0.398$, with unadjusted $p < 0.05$ only in 5-session gold at $0.044$ and 22-session WTI at $0.049$). Testing the full teacher against its nested code-zeroed restriction ($e_t=0$) likewise yields zero significant gains, with negative CW statistics in six of nine cells (copper 5d $-2.63$, WTI 5d $-1.99$, copper 22d $-1.84$).

For non-nested comparisons of the compact teacher against matched direct supervision, two-sided HLN finite-sample Diebold--Mariano tests pass Holm correction in zero of nine historical cells ($p_{\rm HLN,Holm} \ge 0.607$; WTI 22d has $\text{HLN}=+1.83$, unadjusted $p=0.067$). In the 152-date 2026 sample, only 5-session gold passes ($\text{HLN}=+3.24$, $p_{\rm HLN,Holm} = 0.0133$ at horizon bandwidth and $0.0051$ at bandwidth 20), while the remaining eight cells have $p_{\rm HLN,Holm} \ge 0.61$. Across the nine historical development cells, Hansen's Model Confidence Set (4,999 block resamples) retains \texttt{persistence}, \texttt{boosting}, and both compact recurrent arms in all nine cells at both the 90\% and 95\% levels, while channel-independent patches survive in seven and eight cells, respectively. By contrast, the compact teacher survives in only two cells under $\widehat{\mathcal{M}}_{90\%}$ and four under $\widehat{\mathcal{M}}_{95\%}$, and joint-channel patch attention survives in zero and one.

Directional and ensemble checks yield the same pattern. On non-overlapping one-session moves across 1,597--1,601 nonzero test days per market, Pesaran--Timmermann tests show that the 3-seed mean compact teacher is indistinguishable from chance, with every Holm-adjusted two-sided $p$-value equal to $1.000$ (Table~\ref{tab:econ-dev-suite}). Market-level directional accuracy stays near 51\% across all three commodities (50.78\% in copper, 50.91\% in gold, and 51.91\% in WTI), with Matthews correlation coefficients between $0.011$ and $0.020$ (unadjusted $p_{\rm PT} \ge 0.211$). Averaging predictions across the three seeds before squaring lowers compact teacher RMSE by 0.98--2.69\% historically (seed variance accounts for 1.94--5.31\% of MSE), yet fails to beat persistence in any historical or 2026 cell. The 3-seed teacher ensemble still trails persistence by 0.65--7.61\% historically and by 1.40--47.16\% in 2026.

\begin{figure}[tbp]
\centering
\includegraphics[width=\linewidth]{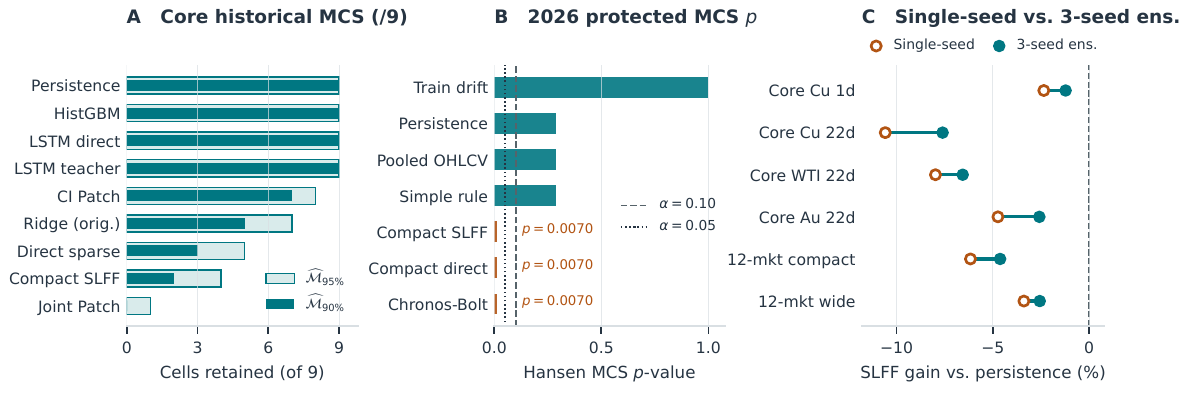}
\caption{Summary of the econometric inference suite across development and protected 2026 panels. \textbf{A:} Core historical Hansen Model Confidence Set survival counts across the nine market--horizon cells ($\widehat{\mathcal{M}}_{90\%}$ and $\widehat{\mathcal{M}}_{95\%}$). \textbf{B:} Hansen MCS $p$-values on the 2026 protected twelve-market panel. \textbf{C:} Single-seed risk versus 3-seed ensemble RMSE gain relative to persistence across development and transfer panels.}
\label{fig:econ-summary}
\end{figure}

\subsection{Causal Code Interventions and Auxiliary Supervision}
\label{sec:code-interventions}
\begin{figure}[tbp]
\centering
\includegraphics[width=\linewidth]{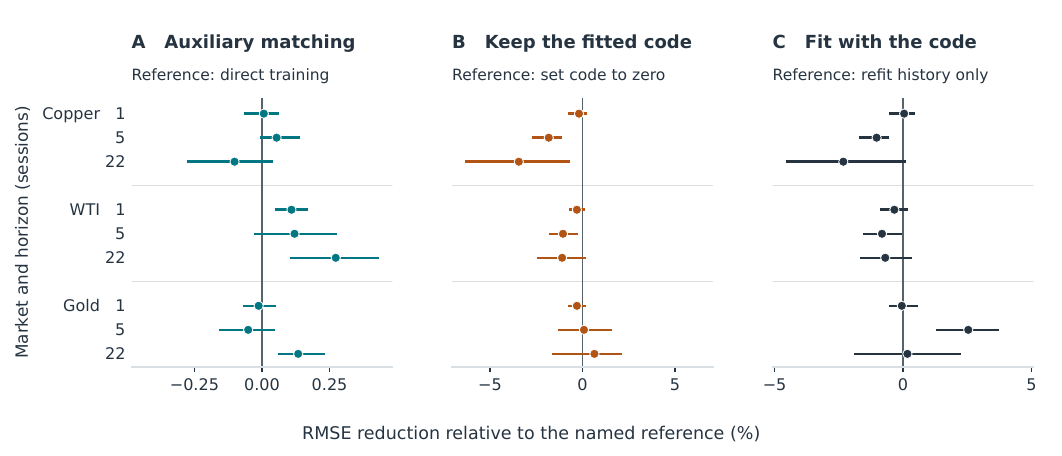}
\caption{Incremental contributions on the seven historical test years (positive favors the model named first; horizontal bars show pointwise 95\% paired block intervals). \textbf{A:} Adding auxiliary teacher matching ($\beta=1$) to direct training. \textbf{B:} Issuing the teacher-trained code $h_t+We_t$ versus suppressing it to zero ($h_t$) inside the exact same fitted network. \textbf{C:} Full teacher-trained model versus an independently refitted 3,907-parameter history-only network.}
\label{fig:code-supervision}
\end{figure}

Comparing $\mathcal{L}_{\rm substitution}$ against $\mathcal{L}_{\rm direct}$ changes both the decoder's training input and the encoder's target. To isolate what the deployed latent code $W e_t$ contributes at issue time, we apply Proposition~\ref{prop:mse-decomp} directly by setting $e_t = 0$ inside each frozen teacher-trained network while keeping all weights of $h_t = B(X_t)$ fixed (Table~\ref{tab:code-zero} and Figure~\ref{fig:code-supervision}).

Suppressing the teacher-trained code lowers forecast error in seven of nine historical cells and in all nine 2026 cells (Figure~\ref{fig:code-supervision}B). Across historical cells, the issued code contribution $W e_t$ has RMS equal to 12.5--19.7\% of realized price-change RMS. In five-session copper, its cross-moment with the history residual is negative, so issuing the code raises RMSE from 0.1410 to 0.1436 USD/lb ($-1.82\%$ gain, 95\% interval $[-2.72, -1.13]\%$). Even in the single 2026 cell where the teacher beat matched direct training (5-session gold, 184.81 versus 187.78 USD/oz), suppressing the teacher's own code reduces RMSE further to 180.63 USD/oz ($G_0 = -2.31\%$). Comparing against a separately refitted history-only network (Figure~\ref{fig:code-supervision}C) adds an informative distinction: in historical 5-session gold, the teacher's frozen history head scores 48.97 USD/oz versus 50.20 for the standalone history-only refit. Joint training with a hindsight branch can therefore regularize the history head even when issuing the predicted code at deployment adds noise.

Adding the teacher-matching loss as an auxiliary objective ($\mathcal{L}_{\rm auxiliary}$, $\beta=1$; Figure~\ref{fig:code-supervision}A) yields three tiny Holm-significant historical gains over direct training, the largest being +0.273\%. In the within-batch cyclic permutation negative control, which breaks the pairing between each input $X_i$ and its own teacher displacement, only one-session WTI retains a significant advantage for true pairing, and none of the historical auxiliary gains survive multiplicity adjustment in the 2026 period.

\begin{table}[tbp]
\centering
\small
\caption{Causal intervention on the issued latent code in the compact teacher-trained model. Historical columns report native-unit RMSE for the full issued forecast $h_t+We_t$, the same fitted weights with the code suppressed ($h_t$, i.e.\ $e_t=0$), and an independently refitted 3,907-parameter history-only network. $G_0$ is the percentage RMSE reduction of the full forecast relative to setting $e_t=0$; $G_R$ is the reduction relative to the refitted history-only network. Negative $G_0$ means suppressing the code lowers forecast error.}
\label{tab:code-zero}
\setlength{\tabcolsep}{4.5pt}
\begin{tabular}{llrrrrrrr}
\toprule
 & & \multicolumn{5}{c}{Historical folds (2013--2025)} & \multicolumn{2}{c}{Later (2026)} \\
\cmidrule(lr){3-7}\cmidrule(lr){8-9}
Market & $q$ & Full & Code $=0$ & Refitted & $G_0$ (\%) & $G_R$ (\%) & $G_0$ (\%) & $G_R$ (\%) \\
\midrule
Copper & 1  & 0.0643 & 0.0641 & 0.0643 & $-0.19$ & $+0.04$ & $-0.17$ & $-0.24$ \\
       & 5  & 0.1436 & 0.1410 & 0.1422 & $-1.82$ & $-1.03$ & $-0.48$ & $+1.08$ \\
       & 22 & 0.2708 & 0.2618 & 0.2646 & $-3.44$ & $-2.32$ & $-5.53$ & $-1.86$ \\
\addlinespace[2pt]
WTI    & 1  & 1.37   & 1.36   & 1.36   & $-0.30$ & $-0.34$ & $-0.34$ & $-0.10$ \\
       & 5  & 2.96   & 2.93   & 2.94   & $-1.05$ & $-0.82$ & $-5.07$ & $-3.53$ \\
       & 22 & 5.84   & 5.78   & 5.80   & $-1.10$ & $-0.69$ & $-12.99$ & $-11.09$ \\
\addlinespace[2pt]
Gold   & 1  & 22.86  & 22.79  & 22.85  & $-0.30$ & $-0.05$ & $-0.55$ & $+0.55$ \\
       & 5  & 48.93  & 48.97  & 50.20  & $+0.08$ & $+2.54$ & $-2.31$ & $-2.47$ \\
       & 22 & 105.49 & 106.17 & 105.67 & $+0.64$ & $+0.17$ & $-8.58$ & $-14.04$ \\
\bottomrule
\end{tabular}
\end{table}

\subsection{Latent Factor Validity Audit}
\label{sec:factor-audit}
We evaluate the deployed compact codes with four held-out interpretability diagnostics across the 21 historical fold--seed fits per market. First, we inspect sparsity, alignment, and cross-seed coordinate identity (Table~\ref{tab:factor-identity}). Despite the $\ell_1$ penalty and 0.06 soft threshold, roughly 12.8 of 16 encoder coordinates remain active ($|e_{tj}|>10^{-3}$) at a typical origin. Test alignment $R^2_{\rm align} = 1 - \sum_t\lVert e_t - T_t\rVert_2^2/\sum_t\lVert T_t - \bar{T}\rVert_2^2$ is strictly negative in all three markets ($-0.097$, $-0.039$, and $-0.127$), showing that encoder--teacher discrepancy exceeds the teacher's own variance around its mean. Matching axes one-to-one across seed pairs via signed permutation maximized on validation data produces average held-out test correlations of only 0.166--0.189 across 336 matched axes per market, providing little evidence that individual coordinates preserve stable identities across refits.

\begin{figure}[tbp]
\centering
\includegraphics[width=0.92\linewidth]{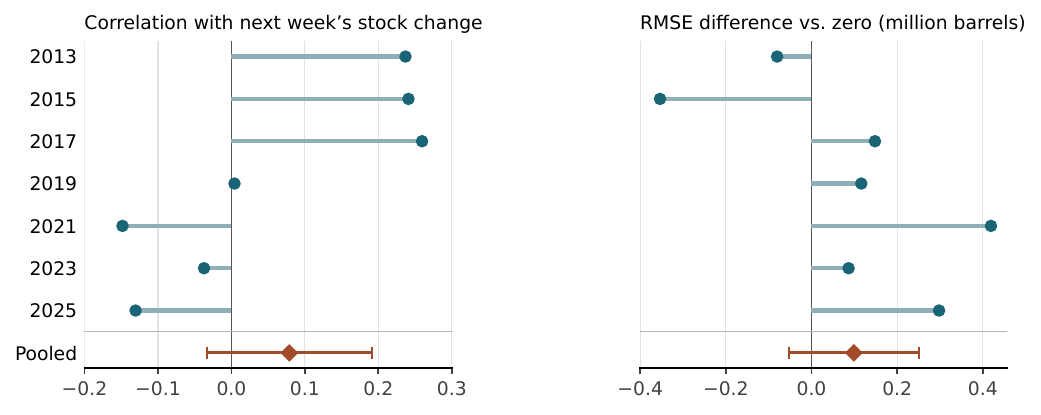}
\caption{Held-out WTI encoder association with next week's U.S.\ commercial crude oil inventory change (EIA \texttt{WCESTUS1}, 48 weeks per test year, 336 weeks pooled). Positive correlations preserve the validation-selected sign; positive RMSE differences indicate worse error than predicting zero change. Pooled bars are pointwise 95\% four-week circular-block bootstrap intervals.}
\label{fig:factors-inventory}
\end{figure}

We next test whether any coordinate tracks external volatility or physical observables out of sample. Selecting the single coordinate with the largest absolute validation correlation against an observable and freezing its index, sign, and scaling on test dates gives weak results even for the in-sample-known trailing 20-session RMS price change ($r = -0.054$ in copper, $0.223$ in WTI, and $0.080$ in gold). Against strictly lagged external implied-volatility changes (\texttt{OVX} for WTI, \texttt{GVZ} for gold), test correlations fall to $0.046$ and $0.022$. For next week's change in U.S.\ commercial crude oil stocks excluding SPR (EIA \texttt{WCESTUS1}, 336 held-out Friday weeks with a 21-day reporting buffer), the validation-selected WTI coordinate (mean validation $|r| = 0.300$) achieves a test correlation of only $r = 0.079$ (95\% four-week-block interval $[-0.033, 0.191]$; Figure~\ref{fig:factors-inventory}). Its linearly calibrated inventory forecast records an RMSE of 5.39 million barrels versus 5.29 for zero change and 5.29 for a seasonal sine/cosine calendar regression (paired excess +0.10 million barrels, $[-0.05, 0.25]$), with sign reversals across years.

Scheduled FOMC policy announcements provide a separate event-study check across 49 eligible post-FOMC sessions per market (strictly after statement release), matched against non-event dates in the same calendar year, month, and weekday. Out of sample, the validation-oriented coordinate moves in the opposite direction ($-0.12$, $-0.19$, and $-0.24$ validation standard deviations for copper, WTI, and gold), and one-session forecast excess MSE over persistence after FOMC statements is negative for both teacher and direct models alike (Table~\ref{tab:calendar-errors} in Appendix~\ref{app:tables}).

Finally, exact dictionary coordinate perturbations test whether individual coordinates exert stable directional effects (Table~\ref{tab:factor-perturb}). Under the linear decoder $f_t = h_t + We_t$, perturbing the volatility-oriented coordinate $j$ by $+a_j d_j$ shifts the native price forecast by exactly $s_t^{(20)}\sqrt{q}\,W_{qj}a_j d_j$, which we verified numerically to $3\times 10^{-14}$ across all 43,407 archived predictions. Across the 21 fits per market, however, no market--horizon cell maintains a consistent directional sign (for example, 15 positive versus 6 negative in 1-session WTI, and 5 positive versus 16 negative in 5-session gold).

\begin{table}[tbp]
\centering
\small
\caption{Latent coordinate diagnostics for the deployed compact teacher across the seven historical folds (21 fold--seed fits per market). Active coordinates have $|z_j|>10^{-3}$. $R^2_{\rm align}$ measures test agreement between deployed encoder $e_t$ and hindsight teacher $T_t$ relative to the teacher test mean. Matched-axis correlations maximize signed one-to-one axis assignment on validation data across seed pairs (336 comparisons per market) and evaluate the frozen pairing and sign out of sample.}
\label{tab:factor-identity}
\begin{tabular}{lrrrrr}
\toprule
 & \multicolumn{2}{c}{Active coordinates (of 16)} & & \multicolumn{2}{c}{Matched-axis correlation} \\
\cmidrule(lr){2-3}\cmidrule(lr){5-6}
Market & Encoder & Teacher & $R^2_{\rm align}$ & Validation & Test \\
\midrule
Copper & 12.91 & 12.36 & $-0.097$ & 0.302 & 0.179 \\
WTI    & 12.75 & 12.44 & $-0.039$ & 0.318 & 0.166 \\
Gold   & 12.93 & 12.46 & $-0.127$ & 0.306 & 0.189 \\
\bottomrule
\end{tabular}
\end{table}

\begin{table}[tbp]
\centering
\small
\caption{Exact dictionary perturbation of the validation-selected trailing-volatility coordinate ($e_{tj}\mapsto e_{tj}+a_j d_j$, holding $h_t$ and all other coordinates fixed). Positive counts span 21 fold--seed fits per cell. Magnitudes report the median across fits of $|W_{qj}a_j d_j|$ in horizon-scaled trailing RMS units (0.020 equals 2\% of $s_t^{(20)}\sqrt{q}$). No market--horizon cell exhibits a consistent response sign across fits.}
\label{tab:factor-perturb}
\begin{tabular}{lrrr@{\hspace{2em}}rrr}
\toprule
 & \multicolumn{3}{c}{Fits with positive response (of 21)} & \multicolumn{3}{c}{Median absolute response} \\
\cmidrule(lr){2-4}\cmidrule(lr){5-7}
Market & $q=1$ & $q=5$ & $q=22$ & $q=1$ & $q=5$ & $q=22$ \\
\midrule
Copper & 13 & 14 & 8  & 0.020 & 0.022 & 0.020 \\
WTI    & 15 & 9  & 9  & 0.023 & 0.023 & 0.022 \\
Gold   & 10 & 5  & 10 & 0.029 & 0.021 & 0.027 \\
\bottomrule
\end{tabular}
\end{table}

As a direct empirical test of Proposition~\ref{prop:alignment}, we sweep the anchor strength $\mu \in \{0.01, 0.1, 1.0\}$ on the 2025 copper fold while holding every other setting fixed (Appendix~\ref{app:solver}). Raising $\mu$ lifts test alignment $R^2_{\rm align}$ from $-0.053$ to $-0.042$ to $+0.210$. Over the same sweep, however, mean seed-level forecast RMSE barely moves and shifts in opposite directions across horizons, changing from 0.12502 to 0.12480 USD/lb at $q=1$, rising from 0.28663 to 0.28831 at $q=5$, and moving from 0.5223 to 0.5170 at $q=22$. Tighter encoder--teacher agreement reflects pulling the teacher toward the encoder rather than recovering additional forecastable signal.

\section{Recurrent Calibration Controls and External Transfer Across Twelve Markets}
\label{sec:transfer}

\subsection{Longer-Trained Recurrent Models and the WTI Amplitude Mechanism}
To test whether linear decoding or short training budgets account for the compact results, we first run two smaller recurrent checks. A 16-unit dual-LSTM pair (7 folds, seed 11) yields no Holm-significant teacher gain and increases 5-session gold RMSE by 2.70\% ($p_{\rm Holm}=0.0414$). Similarly, a 4-epoch 128-unit dual-LSTM pair with a zero-initialized residual head (2021, 2023, and 2025; seed 11) produces teacher--direct differences below 0.05\% in every cell (Appendix~\ref{app:tables}).

\begin{figure}[tbp]
\centering
\includegraphics[width=0.76\linewidth]{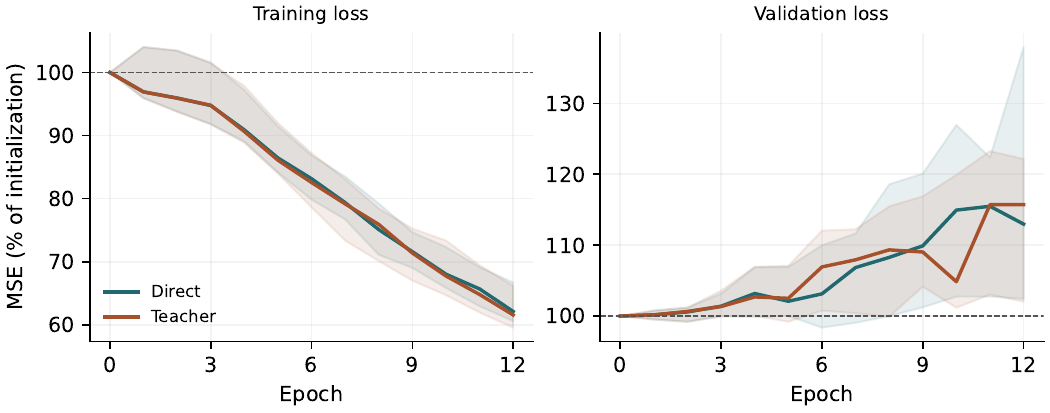}
\caption{Optimization dynamics in the longer-trained 128-unit recurrent pair (medians and interquartile bands across 27 market--year--seed fits per arm, scaled by initialization MSE). Validation evaluates issued forecasts; overfitting begins early in both training arms.}
\label{fig:wide-curves}
\end{figure}

We therefore analyze the longer-trained, three-seed, 421,075-parameter dual-LSTM pair with nonzero Xavier output initialization and 12--36 epochs of training across 2021, 2023, and 2025 (54 fits total). Training loss decreases in all 54 fits, and deployed validation loss improves over initialization in 18 of 27 direct fits and 17 of 27 teacher fits. Despite 12--24 completed epochs, validation typically selects epoch 2 (Figure~\ref{fig:wide-curves}).

On raw test log-price RMSE, the recurrent teacher beats matched direct training in all nine development cells (Table~\ref{tab:long-recurrent}). The largest difference appears in 22-session WTI, where the teacher achieves a +22.22\% gain over direct training (95\% interval $[13.33, 29.80]\%$), alongside +1.34\% and +5.22\% gains at 1 and 5 sessions; all three pass nine-cell Holm adjustment. Allowing validation to select the untrained epoch-zero checkpoint leaves the WTI 22-session gap intact at +22.43\% ($[13.47, 30.06]\%$; Table~\ref{tab:zero-recurrent} in Appendix~\ref{app:tables}). In absolute terms, however, direct log-RMSE is 0.12750 and teacher log-RMSE is 0.09917 against 0.08516 for persistence: direct training is 49.72\% worse than persistence, and the teacher remains 16.45\% worse than persistence. In 22-session gold, the teacher beats persistence by +4.41\% but beats training-period drift by only +0.12\% ($[-2.32, 2.44]\%$); the persistence margin therefore reflects gold's upward trend rather than dynamic timing.

\begin{table}[tbp]
\centering
\small
\caption{Longer-trained 128-unit recurrent pair (421,075 parameters, 12--36 epochs, three seeds) in log-price units, pooled over the 2021, 2023, and 2025 development folds (689 copper/gold and 688 WTI origins per horizon). Relative gains are $100(1-\rmse_{\rm teacher}/\rmse_b)$. Note that WTI's raw +22.22\% gain over direct training still leaves the teacher 16.45\% above persistence, while gold's +4.41\% gain over persistence reduces to +0.12\% against training-period drift.}
\label{tab:long-recurrent}
\begin{tabular}{llrrrrrr}
\toprule
 & & \multicolumn{4}{c}{Test log-price RMSE} & \multicolumn{2}{c}{Teacher gain (\%)} \\
\cmidrule(lr){3-6}\cmidrule(lr){7-8}
Market & $q$ & Persist. & Drift & Direct & Teacher & vs.\ Direct & vs.\ Drift \\
\midrule
Copper & 1  & 0.01891 & 0.01891 & 0.01898 & 0.01897 & $+0.03$ & $-0.30$ \\
       & 5  & 0.04217 & 0.04219 & 0.04289 & 0.04272 & $+0.38$ & $-1.26$ \\
       & 22 & 0.07272 & 0.07334 & 0.07701 & 0.07463 & $+3.09$ & $-1.75$ \\
\addlinespace[2pt]
WTI    & 1  & 0.02135 & 0.02137 & 0.02193 & 0.02164 & $+1.34$ & $-1.26$ \\
       & 5  & 0.04599 & 0.04625 & 0.05179 & 0.04909 & $+5.22$ & $-6.14$ \\
       & 22 & 0.08516 & 0.08853 & 0.12750 & 0.09917 & $+22.22$ & $-12.02$ \\
\addlinespace[2pt]
Gold   & 1  & 0.01055 & 0.01053 & 0.01061 & 0.01054 & $+0.68$ & $-0.04$ \\
       & 5  & 0.02277 & 0.02255 & 0.02317 & 0.02241 & $+3.25$ & $+0.60$ \\
       & 22 & 0.04694 & 0.04493 & 0.04608 & 0.04487 & $+2.62$ & $+0.12$ \\
\bottomrule
\end{tabular}
\end{table}

\begin{figure}[tbp]
\centering
\includegraphics[width=\linewidth]{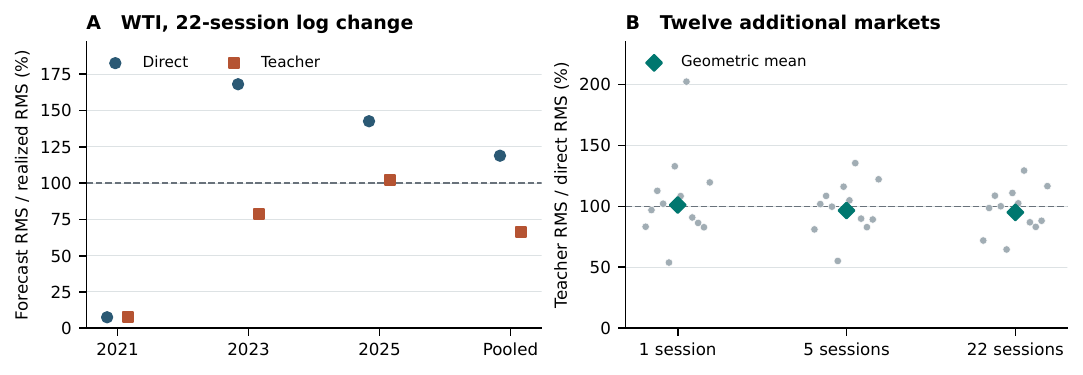}
\caption{Uncalibrated forecast amplitude in the 128-unit recurrent pair. \textbf{A:} Ratio of RMS forecast log change to RMS realized log change for 22-session WTI by fold and pooled. \textbf{B:} Geometric mean teacher-to-direct forecast RMS ratios across the twelve transfer markets (native price changes); grey points show individual markets and diamonds show cross-market geometric means.}
\label{fig:wide-size}
\end{figure}

Inspecting forecast amplitudes explains the WTI pattern (Figure~\ref{fig:wide-size}A). In 2021, both arms issue small changes (about 8\% of realized RMS) and essentially tie. In 2023, direct forecasts reach 168\% of realized RMS versus 79\% for the teacher (where teacher RMSE is 35.60\% lower), and in 2025 the corresponding sizes are 143\% versus 102\% (9.01\% teacher gain). Pooled across all three years, RMS forecast size is 119\% of realized volatility for direct training compared with 66\% for the teacher, with a teacher--direct forecast correlation of 0.62.

\begin{figure}[tbp]
\centering
\includegraphics[width=\linewidth]{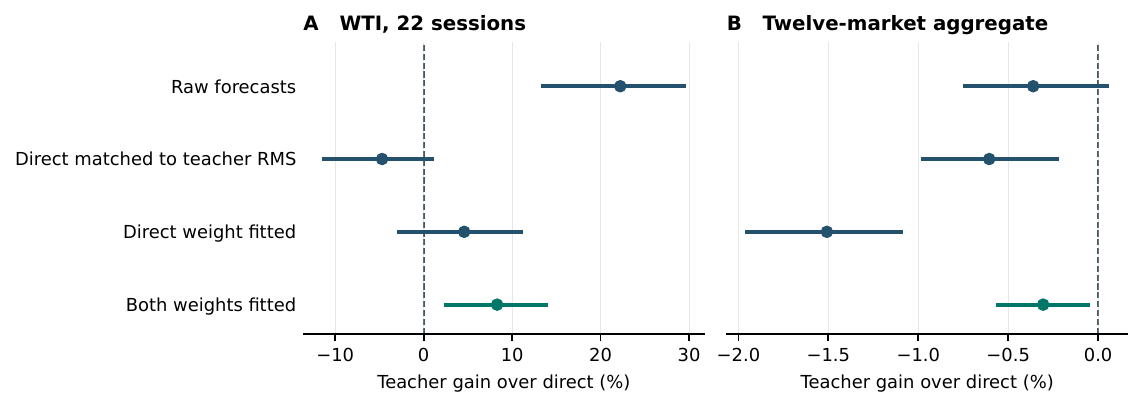}
\caption{Recurrent teacher gain under forecast-size and validation-shrinkage controls (9,999 paired 22-session circular-block draws; positive favors the teacher). \textbf{A:} Pooled 22-session WTI log-change losses. \textbf{B:} Equal-weight geometric aggregate over 108 market--year--horizon cells across the twelve external transfer markets (native price changes).}
\label{fig:recurrent-shrinkage}
\end{figure}

To separate amplitude regularization from directional skill, we apply two post hoc validation-only controls to the same archived checkpoints. First, \emph{validation shrinkage} scales each arm's test predictions by $w = \min(1, \max(0, \sum y f / \sum f^2))$ estimated on the preceding validation year (shared across seeds). Second, \emph{amplitude matching} scales only the direct forecast by $\min(1, \operatorname{RMS}_{\rm val}(f_{\rm teacher})/\operatorname{RMS}_{\rm val}(f_{\rm direct}))$ without using validation targets. At 22 sessions in WTI (Figure~\ref{fig:recurrent-shrinkage}A), the raw +22.22\% gap drops to +4.58\% ($[-3.00, 11.18]\%$) against validation-calibrated direct and flips to $-4.71\%$ ($[-11.53, 1.14]\%$) against size-matched direct. Calibrating both arms still favors the teacher by +8.30\% ($[2.34, 14.01]\%$), although calibrated teacher error remains 11.91\% above persistence. Excessive direct-model forecast amplitude therefore explains most, though not all, of the raw WTI gap.

\subsection{External Transfer Across Twelve Additional Commodity Markets}
To test whether any development-market effect generalizes beyond copper, WTI, and gold, we locked the training rules, universe (all 12 remaining markets in the 15-market archive), horizons, and decision criteria in \texttt{breadth/PROTOCOL.md} before fitting. The compact study comprises 756 fits (3 rules $\times$ 3 seeds $\times$ 7 odd years $\times$ 12 markets, yielding 57,825 market--origin--horizon cells before seed duplication), and the recurrent transfer study adds 216 fits across 2021, 2023, and 2025.

\begin{figure}[tbp]
\centering
\includegraphics[width=\linewidth]{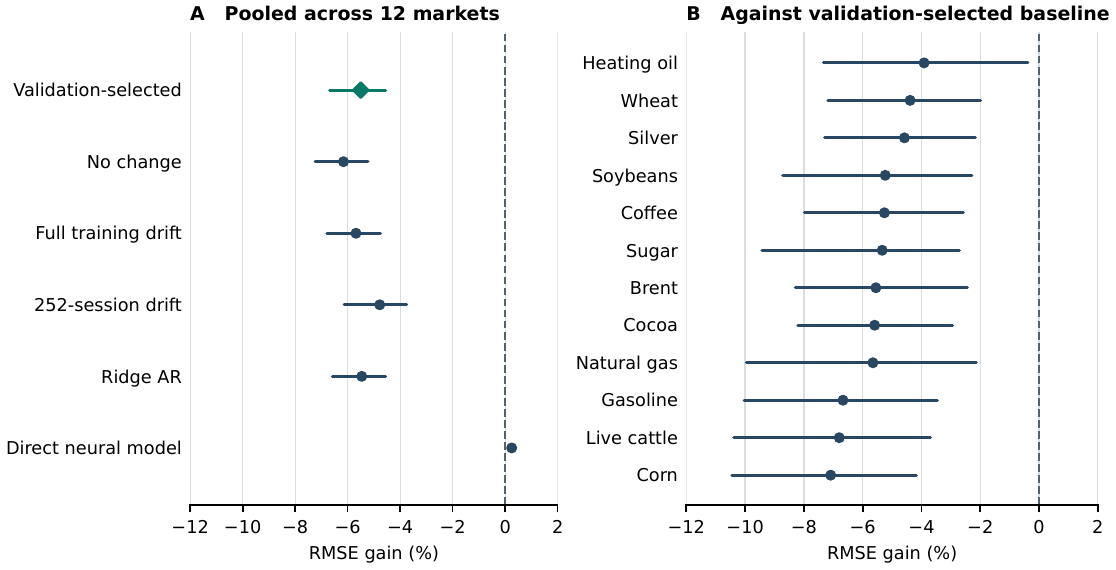}
\caption{Compact teacher performance across the twelve transfer markets (756 fits, 2013--2025). \textbf{Left:} Equal-cell geometric RMSE gains under \eqref{eq:basket-agg} against matched direct training, the validation-selected simple rule, training drift, and persistence. \textbf{Right:} Per-market gains relative to the validation-selected simple rule. Bars indicate pointwise 95\% synchronized 22-session block intervals.}
\label{fig:external-benchmarks}
\end{figure}

\paragraph{Compact transfer results (Figure~\ref{fig:external-benchmarks}).}
Against matched direct training, the compact teacher lowers equal-cell geometric mean RMSE by +0.25\% (95\% synchronized block interval $[0.12, 0.38]\%$). Against every simple benchmark, however, it trails by a wide margin: excess RMSE is +6.16\% ($[5.23, 7.24]\%$) above persistence, +5.68\% ($[4.76, 6.79]\%$) above training drift, and +5.50\% ($[4.56, 6.69]\%$) above the validation-selected simple menu (which itself trails persistence by 0.62\%). The teacher beats the selected simple rule in only 28 of 252 market--year--horizon cells and loses in every market aggregate, every year aggregate, and every horizon (+3.02\%, +4.46\%, and +9.12\% excess at $q=1, 5, 22$). Leave-one-market-out excesses stay tightly grouped between 5.36\% and 5.65\%, and 44- or 66-session blocks keep intervals near 4.5--6.7\%. Applying Proposition~\ref{prop:mse-decomp} to the correction $C = f - b$ normalized by simple-benchmark MSE shows that squared corrections cost an average 17.76\% of benchmark MSE, while their covariance with realized residuals recovers only 5.18\% (positive in 167 of 252 cells, but large enough to offset $\overline{C^2}$ in only 28).

Allowing validation to shrink each compact forecast $f$ toward its selected simple rule $b$ via $b + w(f - b)$ over $w \in \{0, 0.1, 0.25, 0.5, 0.75, 1\}$ sets the teacher's weight to zero in 139 of 252 cells. The blended teacher still trails the selected rule by 0.18\% ($[-0.10, 0.52]\%$), and its advantage over the identically blended direct model disappears at $-0.004\%$ ($[-0.090, 0.079]\%$).

\paragraph{Recurrent transfer results (Figure~\ref{fig:wide-size}B and Figure~\ref{fig:recurrent-shrinkage}B).}
Across the 216 recurrent transfer fits (converted to native changes via $P_t[\exp(\hat{r}_{t,q})-1]$), the raw teacher trails direct training by $-0.36\%$ ($[-0.75, 0.06]\%$). It also incurs +3.39\% excess error over persistence, +2.73\% over the selected simple rule, and +3.00\% in log units. Teacher forecast amplitude is smaller than direct in only 46 of 108 cells (geometric mean ratio 0.976; Figure~\ref{fig:wide-size}B), so the large amplitude reduction seen in WTI is atypical across markets. Applying the same validation controls yields teacher gains of $-0.61\%$ ($[-0.99, -0.22]\%$) against size-matched direct and $-1.51\%$ ($[-1.96, -1.08]\%$) against calibrated direct. When both arms are calibrated, the teacher still trails by $-0.31\%$ ($[-0.57, -0.05]\%$), while calibrated teacher and direct forecasts remain 2.16\% and 1.85\% above persistence (with validation slopes zeroed in 19 and 26 of 108 cells, respectively). Neither the raw nor the calibrated WTI recurrent advantage transfers to the broader twelve-market basket.

\subsection{Protected 2026 Redesign and Frozen Foundation-Model Benchmark}
To check whether a teacher-free, strongly regularized architecture anchored at persistence can improve upon persistence on previously withheld 2026 outcomes across the twelve external markets (152 origins per market, 5,472 forecasts total), we ran a locked historical champion selection between two zero-anchored candidates: a pooled cross-market OHLCV correction (choosing ridge or shallow HistGBM with analytical validation shrinkage) and a delay-aware online ridge model. On 2013--2025 history, the pooled model achieved +0.149\% excess error over persistence versus +0.224\% for the online model, so it was fixed as the selected candidate before computing 2026 test errors.

On the 5,472 protected 2026 forecasts, the pooled model beats the refitted compact teacher by +8.32\% (the compact teacher trails persistence by +9.29\% on the same dates), yet still incurs +0.19\% excess RMSE over persistence (95\% interval $[0.009, 0.331]\%$) and +0.55\% over training drift ($[0.18, 0.87]\%$). Validation selected exact persistence in 15 of 36 market--horizon cells (2,280 forecasts), and the pooled model's RMS correction was just 1.39\% of realized RMS.

On the same 5,472 outcomes, we also scored a frozen public time-series foundation model, \texttt{Chronos-Bolt-Tiny} (8,652,672 parameters, 28 November 2024 checkpoint strictly predating 2026 targets) \citep{ansari2024chronos,amazon2024chronosbolt}, using 512 prior closes and its native 0.5-quantile prediction without local retraining. \texttt{Chronos-Bolt-Tiny} trails persistence by +8.22\% ($[6.33, 10.38]\%$), with horizon excesses of 10.59\%, 7.77\%, and 6.33\% at $q = 1, 5, 22$. It beats persistence in only 2 of 36 cells, ties the compact teacher (+0.98\%, $[-3.42, 5.22]\%$), and trails the attenuated pooled model by +8.01\% ($[6.13, 10.24]\%$). Although this single zero-shot checkpoint uses a different univariate context and quantile loss than our fitted networks, it shows how difficult persistence remains even for pretrained forecasters on daily commodity futures.

Hansen's Model Confidence Set and Clark--West nested tests on the 152-date protected 2026 twelve-market panel separate the simple rules from the neural models cleanly (Table~\ref{tab:mcs-protected} in Appendix~\ref{app:econometrics}). Both $\widehat{\mathcal{M}}_{90\%}$ and $\widehat{\mathcal{M}}_{95\%}$ retain \texttt{drift\_train} (normalized MSE 0.9933, MCS $p=1.000$) alongside \texttt{persistence} (1.0000), \texttt{pooled} (1.0040), and \texttt{simple\_selected} (1.0121), each with MCS $p=0.2894$. By contrast, the compact teacher (1.2358), compact direct (1.2542), and \texttt{Chronos-Bolt-Tiny} (1.1797) are all eliminated at $p=0.0070$. Under Clark--West tests against nested persistence, only \texttt{drift\_train} is significant ($\text{CW}=+2.50, p=0.0063$), while the compact teacher ($p=0.374$), pooled redesign ($p=0.954$), and \texttt{Chronos-Bolt-Tiny} ($p=0.986$) fail. Three-seed ensembling lowers twelve-market compact teacher excess error over persistence only from +6.16\% to +4.62\% (and wide recurrent excess from +3.39\% to +2.56\%), so every qualitative conclusion stands.

\section{Signal-to-Noise Regime Transition and Contract-Roll Robustness}
\label{sec:snr-rolls}

\subsection{Controlled Signal-to-Noise Regime Experiment}
\label{sec:snr-transition}

To determine whether the empirical failures reflect an inherent flaw in the proximal teacher or the low signal-to-noise ratio of daily commodity futures, we bridge our results with positive theoretical findings for privileged time-series learning \citep{karlsson2022privileged}. Specifically, we run a deterministic synthetic experiment implementing the exact compact proximal solver \eqref{eq:energy}--\eqref{eq:ista} and matched AdamW direct-versus-substitution updates in pure NumPy with finite-difference-verified analytical gradients (\texttt{slff/snr\_experiment.py}).

\paragraph{Synthetic data-generating process and architectural variants.}
Across five seeds ($s \in \{11, 29, 47, 73, 101\}$) and six true predictability levels ($R^2_{\rm true} \in \{0.60, 0.35, 0.15, 0.05, 0.01, 0.002\}$) spanning high-SNR engineering series down to daily commodity-futures SNR, we generate stationary mildly autocorrelated inputs $x_t \in \R^{24}$ ($\phi = 0.35$; $n_{\rm train}=1{,}600$, $n_{\rm val}=400$, $n_{\rm test}=1{,}000$, using training-only standardization clipped at $\pm 8\sigma$). Four sparse ground-truth latent factors $z^{\rm true}_t = S_{0.35}(\tanh(x_t^\top U_{\rm true}))$ (roughly 45\% active per timestamp) combine with a linear context term (65\% sparse-factor variance share, 35\% linear-context share) through horizon-specific loadings $W_{\rm true} \in \R^{3\times 4}$ to form a standardized predictable signal $s_t$. Observed targets follow $y_t = \sqrt{R^2_{\rm true}}\,s_t + \sqrt{1 - R^2_{\rm true}}\,\varepsilon_t$ with $\varepsilon_t \sim \mathcal{N}(0, I_3)$, so exact persistence MSE equals $1.0$ in every regime. We compare two matched architectures sharing identical initialization, hyperparameters ($\lambda=0.04, \mu=0.1, K=10, \beta=1, \gamma=0.005$, patience 6), and validation checkpointing: a \emph{pure bottleneck} ($f_t = W e_t$, disabling $h_t$) that routes all signal through the sparse code, and the \emph{full bypass} architecture ($f_t = h_t + W e_t$) matching our empirical compact model.

\begin{figure}[tbp]
\centering
\includegraphics[width=\linewidth]{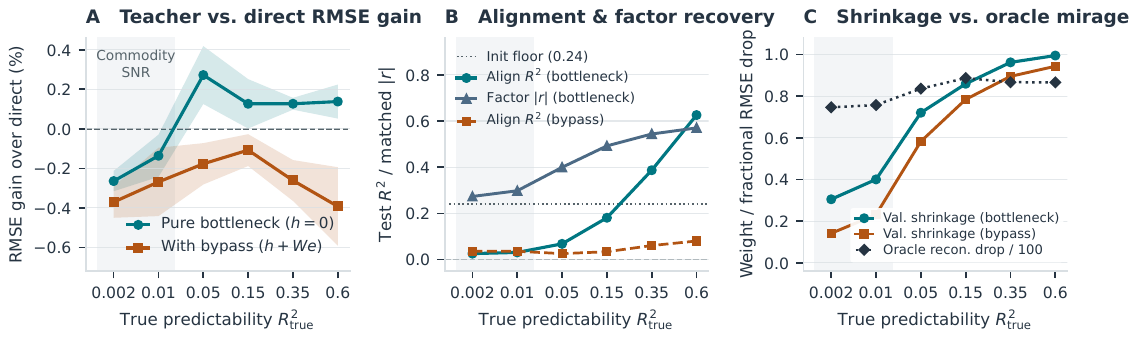}
\caption{Controlled synthetic SNR transition across $R^2_{\rm true} \in \{0.60, 0.35, 0.15, 0.05, 0.01, 0.002\}$ (means and standard errors across 5 seeds) for the \emph{pure bottleneck} ($f_t=W e_t$) and \emph{full bypass} ($f_t=h_t+W e_t$) architectures. Hindsight supervision aids forecasting and factor recovery in a pure bottleneck at high and moderate SNR, reverses sign at commodity-like SNR ($R^2_{\rm true}\le 0.01$), and loses its signal when the parallel bypass $h_t$ is present even at high SNR, while target-conditioned reconstruction remains at 75--89\% across all regimes.}
\label{fig:snr-transition}
\end{figure}

\begin{table}[tbp]
\centering
\caption{Controlled synthetic signal-to-noise (SNR) transition across six levels of true multi-horizon predictability $R^2_{\rm true}$ (means over 5 seeds; $n_{\rm train}=1{,}600$, $n_{\rm val}=400$, $n_{\rm test}=1{,}000$, 4 sparse latent factors). \emph{Pure bott.}\ sets $f_t = W e_t$ ($h_t \equiv 0$); \emph{Full byp.}\ matches the empirical compact architecture $f_t = h_t + W e_t$. Gains (\emph{vs.\ Pers.}, \emph{vs.\ Dir.}, \emph{Code $G_0$}, and \emph{Oracle}) are percentages (\%). Recovery $|r|$ reports matched-axis correlation with the four ground-truth factors (untrained initialization floor $= 0.239$). Shrinkage $w$ is validation-optimal scalar shrinkage toward zero; RMS ratio is the forecast amplitude ratio $\operatorname{RMS}(f_{\rm teacher})/\operatorname{RMS}(f_{\rm direct})$.}
\label{tab:snr-transition}
\begingroup\footnotesize\setlength{\tabcolsep}{2.8pt}
\begin{tabular}{lrrrrrrrrr}
\toprule
Arch. & $R^2_{\rm true}$ & vs.\ Pers. & vs.\ Dir. & Code $G_0$ & Oracle & $R^2_{\rm align}$ & Rec.\ $|r|$ & Shr.\ $w$ & RMS rat. \\
\midrule
Pure bott. & 0.600 & $+33.25$ & $+0.14$ & $+33.25$ & 86.36 & 0.626 & 0.570 & 0.995 & 0.958 \\
           & 0.350 & $+16.73$ & $+0.13$ & $+16.73$ & 88.03 & 0.387 & 0.544 & 0.962 & 0.976 \\
           & 0.150 & $+5.66$  & $+0.13$ & $+5.66$  & 89.45 & 0.181 & 0.492 & 0.859 & 0.964 \\
           & 0.050 & $+0.89$  & $+0.27$ & $+0.89$  & 86.15 & 0.068 & 0.399 & 0.721 & 1.292 \\
           & 0.010 & $-0.42$  & $-0.14$ & $-0.42$  & 76.96 & 0.031 & 0.298 & 0.400 & 1.198 \\
           & 0.002 & $-0.61$  & $-0.26$ & $-0.61$  & 76.97 & 0.026 & 0.273 & 0.305 & 1.296 \\
\addlinespace[3pt]
Full byp.  & 0.600 & $+33.09$ & $-0.39$ & $+2.18$  & 86.62 & 0.081 & 0.364 & 0.944 & 1.034 \\
           & 0.350 & $+16.58$ & $-0.26$ & $+1.10$  & 86.71 & 0.061 & 0.389 & 0.895 & 1.032 \\
           & 0.150 & $+5.46$  & $-0.11$ & $+0.13$  & 88.67 & 0.034 & 0.338 & 0.784 & 1.026 \\
           & 0.050 & $+0.08$  & $-0.18$ & $-0.20$  & 83.63 & 0.026 & 0.294 & 0.583 & 1.021 \\
           & 0.010 & $-1.59$  & $-0.27$ & $-0.04$  & 75.74 & 0.036 & 0.267 & 0.231 & 1.079 \\
           & 0.002 & $-1.91$  & $-0.37$ & $-0.01$  & 74.63 & 0.036 & 0.261 & 0.142 & 1.109 \\
\bottomrule
\end{tabular}
\endgroup
\end{table}

\paragraph{Failure regimes and in-sample reconstruction behavior.}
Table~\ref{tab:snr-transition} and Figure~\ref{fig:snr-transition} isolate three mechanisms that explain our empirical commodity findings. First, in a pure bottleneck ($h_t \equiv 0$) where all signal must pass through the sparse code, hindsight supervision works at moderate and high predictability ($R^2_{\rm true} \in [0.05, 0.60]$). In that regime, the teacher consistently outperforms matched direct supervision (+0.13\% to +0.27\%), achieves strong encoder--teacher alignment ($R^2_{\rm align} = 0.626$ at $R^2_{\rm true}=0.60$), recovers the four ground-truth latent factors well above the untrained initialization floor ($|r| = 0.570$ versus $0.239$), and needs almost no post hoc validation shrinkage ($w = 0.995$). Once predictability drops to commodity-like levels ($R^2_{\rm true} \le 0.01$), however, the irreducible conditional variance $\E\tr\Var(T\mid X)$ overwhelms the recoverable mean. Below that threshold, the teacher reverses sign against direct training ($-0.14\%$ at $0.01$ and $-0.26\%$ at $0.002$) and trails persistence by $-0.42\%$ to $-0.61\%$. At the same time, forecast RMS rises 20--30\% above direct training, alignment drops to $R^2_{\rm align} = 0.026$, and factor recovery falls near the random floor ($|r|=0.273$).

Second, adding the unconstrained history bypass $h_t$ ($f_t = h_t + W e_t$, matching the empirical compact SLFF) introduces a separate architectural bottleneck failure. Because $h_t$ receives direct forecast gradients on the same inputs $X_t$, it absorbs predictable variance even at $R^2_{\rm true} = 0.60$ and deprives the sparse branch $W e_t$ of useful signal. Under the bypass architecture, encoder--teacher alignment never exceeds $0.081$, teacher training trails matched direct across every SNR level ($-0.39\%$ to $-0.11\%$), and factor recovery drops from $|r|=0.570$ to $0.364$. Moreover, the code-zeroing intervention $G_0$ turns negative for $R^2_{\rm true} \le 0.05$, reproducing the negative code contributions observed on copper, WTI, and gold in Section~\ref{sec:code-interventions}.

Third, across every SNR level and both architectures, supplying realized targets to the ten-step inner solver produces a 74.6--89.4\% reduction in reconstruction RMSE. This holds even at $R^2_{\rm true} = 0.002$, where deployed forecasts are dominated by noise. Hindsight reconstruction accuracy is therefore uninformative about whether a hindsight teacher will improve out-of-sample forecasts.

\subsection{Contract-Roll Robustness and Companion Benchmark Study}
\label{sec:rolls}

Vendor-assembled front-month futures histories splice across delivery months, which can contaminate price changes with contract-roll discontinuities \citep{ma1992rolling,maples2022discontinuity}. To check whether contract rolls mask a hindsight-supervision gain on the three development commodities, we refit the compact matched pair on the contract-identified \texttt{pysystemtrade} archive \citep{carver2026pysystemtrade} for copper, gold, and December-delivery winter WTI across six historical test years through 2023. The sample spans 5,136 copper, 5,092 gold, and 5,114 winter-WTI weekday closes over 2004--2024 (note that winter WTI holds December maturity rather than front-month \texttt{CL=F}). Across all nine market--horizon cells, compact teacher gains over matched direct supervision range from $-0.68\%$ to $+1.05\%$, with no Holm-adjusted significant gain. Restricting test evaluation strictly to windows in which \texttt{PRICE\_CONTRACT} never changes between origin and realization (retaining 884 of 1,408 copper, 635 of 1,390 gold, and 1,266 of 1,398 winter-WTI 22-session origins) yields effects from $-0.69\%$ to $+1.86\%$, again without a consistent teacher advantage. Because this filter alters the evaluated date set and the oil maturity differs from \texttt{CL=F}, it is a sensitivity check rather than a causal roll decomposition.

In a standalone companion study \citep{gupta2026rolls}, we examine the reverse benchmark hazard across seventeen separate contract-identified commodity markets (excluding copper, WTI, and gold) over 2021--2023. When a model uses term-structure spreads, splicing across delivery contracts can produce apparent curve-model RMSE reductions over quote persistence that vanish once evaluated on the fixed contract held at the forecast origin, and that are beaten by a unit-loading expected roll-jump benchmark. Together, both studies show that specifying both the exact delivery-contract target and strong matched baselines is necessary before claiming out-of-sample forecasting gains in commodity futures.

\section{Discussion, Limitations, and Conclusion}
\label{sec:discussion}

\subsection{Why Hindsight Supervision Underperforms in Low-SNR Commodity Markets}
Across two neural architectures, fifteen daily commodity futures markets, and multiple test periods, our evidence points to three mechanisms that explain why hindsight supervision looks persuasive during training yet fails to improve out-of-sample forecasts.

The first mechanism is the disconnect between target-conditioned reconstruction and causal predictability. Even when the convex inner solver approaches its exact optimum and cuts reconstruction RMSE by roughly 70\% empirically (or 75--89\% synthetically down to $R^2_{\rm true}=0.002$), Proposition~\ref{prop:alignment} shows that encoder--teacher error is bounded below by the irreducible conditional variance $\E\tr\Var(T\mid X)$, while raising the anchor $\mu$ shrinks alignment error mechanically without altering the deployed forecast. Our synthetic experiment (Section~\ref{sec:snr-transition}) confirms that hindsight supervision aids factor recovery and forecasting in a pure latent bottleneck at moderate or high predictability ($R^2_{\rm true}\in[0.05,0.60]$). In commodity futures, however, it fails for two distinct reasons: sign reversal into variance injection below $R^2_{\rm true}\approx 0.01$, and signal absorption by the parallel history bypass $h_t$, which captures predictable variance directly from $X_t$.

The second mechanism is implicit amplitude shrinkage. Every favorable matched teacher--direct comparison in our experiments occurred where the directly trained network issued oversized predictions. In twelve-market compact transfer, the small raw teacher edge vanished once both models could shrink toward a simple benchmark; in 22-session WTI recurrent forecasts, direct amplitudes reached 168\% of realized volatility and amplitude matching reversed the raw gap from positive to negative. In addition, the frozen-weight code-zeroing intervention showed that even when hindsight training regularizes the shared history branch (as in 2026 five-session gold), issuing the predicted latent code $W e_t$ at deployment worsens accuracy in most historical and 2026 cells.

The third mechanism is sensitivity to benchmark design. Comparing against a weak multivariate patch attention baseline while omitting channel-independent patches completely reverses the ranking across all nine development cells. Similarly, linear baselines whose Ridge penalty grid saturates at its upper bound manufacture apparent neural wins that disappear once the grid is widened, and scoring against persistence without a historical-drift reference conflates secular trend (as in gold) with dynamic predictability. As analyzed in our companion study \citep{gupta2026rolls}, scoring term-structure models on spliced front-month quotes rather than fixed origin contracts introduces a related target-definition hazard.

\subsection{Diagnostic Controls for Privileged-Information Forecasters}
Future studies proposing hindsight teachers, future-conditioned posteriors, or sparse latent factors for financial time series should report four basic controls alongside headline errors. At the architectural level, every teacher-trained model should be paired with a matched directly supervised baseline sharing identical architecture, parameter count, initialization, minibatch order, and validation stopping rule. Researchers should then run a frozen-weight code-zeroing intervention ($e_t \mapsto 0$ at deployment) paired with the MSE decomposition $2\overline{(Y-H)C}-\overline{C^2}$ to verify whether the issued latent code helps or harms its own history branch.

At the evaluation and interpretation stages, two further checks prevent misattribution. Validation-only amplitude calibration and shrinkage toward persistence and training drift separate genuine representation learning from variance attenuation. Before assigning economic labels to sparse coordinates, authors should also verify factor stability out of sample through fixed-sign cross-seed axis matching, held-out physical observables, and exact decoder perturbations.

\subsection{Limitations}
Several scope boundaries govern these conclusions. The fifteen-market neural experiments evaluate vendor-assembled front-month quote series without daily contract identifiers, execution prices, transaction costs, or roll-return accounting. Our findings therefore apply to statistical forecast accuracy on published price quotes, supplemented by the three-market unchanged-contract check in Section~\ref{sec:rolls} and the separate seventeen-market contract-roll study \citep{gupta2026rolls}. In addition, the four FRED macroeconomic channels come from frozen current-vintage extracts (November 2026) protected by conservative 7- and 10-day publication lags plus a 1-day shift rather than point-in-time ALFRED vintages, so revisions after initial release are not unwound.

Sample length and conditioning impose further boundaries. Both the 2026 development and protected evaluations are retrospective holdouts on already-public data rather than prospectively registered live trading records, and a single partial year contains substantial multi-horizon overlap (only 7.6 twenty-session blocks). All block-bootstrap and econometric intervals likewise condition on the fitted models and observed market calendars rather than sampling an infinite universe of commodities.

Finally, our neural experiments examine finite optimization budgets, compact ten-channel public inputs, and two specific architectures. Richer proprietary information sets (such as high-frequency order flow, real-time physical balances, or cross-sectional panel architectures) and higher-SNR non-financial forecasting domains remain outside this empirical scope.

\subsection{Conclusion}
Hindsight supervision lets a researcher measure three distinct quantities on the same market history: how well a target-informed teacher reconstructs a realized path, how much of that code an encoder recovers before the move occurs, and whether training through the teacher improves the deployed forecast. Across fifteen daily commodity futures markets, the teacher excels at hindsight reconstruction yet delivers no reliable deployment advantage over simple persistence or drift benchmarks, rarely outperforms matched direct supervision once forecast amplitude is calibrated, and produces latent coordinates that fail held-out economic validity checks. When evaluated with matched controls, code-zeroing interventions, amplitude calibration, and controlled signal-to-noise diagnostics, the empirical evidence shows that hindsight reconstruction gains do not translate into out-of-sample forecasting skill in low-SNR commodity futures.

\paragraph{Declaration of generative AI and AI-assisted technologies in the manuscript preparation process.}
During the preparation of this work the author used Claude, ChatGPT, and Gemini to assist with coding, \LaTeX{} formatting, and improving language clarity and grammar. After using these tools/services, the author reviewed and edited the content as needed and takes full responsibility for the content of the published article.

\FloatBarrier
\bibliographystyle{plainnat}
\bibliography{references}

\clearpage
\appendix
\section{Exact Convex Solver Audit and Anchor-Strength Sensitivity}
\label{app:solver}

Table~\ref{tab:solver-audit} documents both hindsight reconstruction accuracy and the strong-convexity optimality audit from Proposition~\ref{prop:solver} across all 63 historical compact teacher fits (three markets $\times$ seven folds $\times$ three seeds). Re-creating all 63 fits reproduced all 43,407 archived deployed predictions at step zero to numerical precision ($<3\times 10^{-14}$ native units). Across the three development markets, ten proximal-gradient steps reduce mean normalized inner energy from 1.000 to 0.291--0.296, lying within 0.70--0.83\% of the 100-step energy (0.289--0.294) and certified by \eqref{eq:gap-cert} to be within 1.22--1.47\% of the exact unique minimizer $z_t^\star$.

\begin{table}[tbp]
\centering
\small
\caption{Hindsight reconstruction accuracy and exact convex solver optimality audit across the 63 historical compact teacher fits (three markets, seven folds, three seeds). Panel A compares native-unit RMSE using the deployed encoder code $e_t$ versus the ten-step target-conditioned code $T_t$ inside the same frozen network. Panel B reports mean inner energy normalized by initialization energy ($k=0$) and the exact strong-convexity optimality gap bound $\|g_{\min}(z_{10})\|_2^2/(2\mu)$ as a percentage of mean step-ten energy (rounded upward).}
\label{tab:solver-audit}
\begingroup\footnotesize\setlength{\tabcolsep}{4pt}
\begin{tabular}{lrrr@{\hspace{1.2em}}rrrr}
\toprule
 & \multicolumn{3}{c}{Panel A: Deployed / Hindsight RMSE} & \multicolumn{4}{c}{Panel B: Solver energy ratio \& gap} \\
\cmidrule(lr){2-4}\cmidrule(lr){5-8}
Market & $q=1$ & $q=5$ & $q=22$ & $k=1$ & $k=10$ & $k=100$ & Gap (\%) \\
\midrule
Copper (USD/lb) & 0.0643 / 0.0195 & 0.1436 / 0.0461 & 0.2708 / 0.0742 & 0.518 & 0.296 & 0.294 & 1.38 \\
WTI (USD/bbl)   & 1.365 / 0.406   & 2.961 / 0.915   & 5.842 / 1.472   & 0.521 & 0.296 & 0.293 & 1.47 \\
Gold (USD/oz)   & 22.86 / 7.40    & 48.93 / 15.70   & 105.49 / 27.79  & 0.507 & 0.291 & 0.289 & 1.22 \\
\bottomrule
\end{tabular}\endgroup
\end{table}

\paragraph{Empirical test of Proposition~\ref{prop:alignment} ($\mu$-sweep on 2025 copper).}
Holding the compact architecture, inputs, splits, and training rule fixed on the 2025 copper fold while varying the proximal anchor $\mu \in \{0.01, 0.1, 1.0\}$ across three seeds raises test encoder--teacher alignment $R^2_{\rm align}$ from $-0.053$ to $-0.042$ to $+0.210$. Over the same sweep, mean seed-level issued RMSE changes from $0.12502$ to $0.12488$ to $0.12480$ USD/lb at $q=1$, rises from $0.28663$ to $0.28754$ to $0.28831$ USD/lb at $q=5$, and moves from $0.5223$ to $0.5170$ USD/lb between endpoints at $q=22$. Strengthening $\mu$ draws the teacher toward the encoder and raises measured alignment without establishing a consistent forecast gain.

\FloatBarrier
\section{Additional Development-Market Tables and Secondary Checks}
\label{app:tables}

This appendix collects the complete native-unit model comparison across all seven compact-panel models (Table~\ref{tab:all-errors}), the exact rolling-origin split counts (Table~\ref{tab:design-splits}), the epoch-zero sensitivity for the longer-trained 128-unit recurrent pair (Table~\ref{tab:zero-recurrent}), and the post-FOMC matched-date one-session error contrast (Table~\ref{tab:calendar-errors}).

\paragraph{Short-budget 128-unit recurrent check (4 epochs, zero-initialized residual head, seed 11).}
On the 2021, 2023, and 2025 development folds (689 copper/gold and 688 WTI origins per horizon), switching from direct to teacher supervision in the 4-epoch zero-initialized 128-unit LSTM alters pooled log-price RMSE by less than 0.05\% in every cell (range $-0.0486\%$ to $+0.0066\%$). Both arms trail persistence in copper ($-0.019\%$ to $-0.075\%$) and WTI ($-0.091\%$ to $-0.694\%$). In gold, both beat persistence (+0.256\%, +0.907\%, and +3.898\% for the teacher versus +3.94\% for direct at $q=1,5,22$), driven primarily by the +6.77\% trend fold in 2025.

\paragraph{Two-market historical restriction (copper and WTI, 2013--2023).}
Restricting the historical compact comparison to copper (1,378 origins) and WTI (1,377 origins) through 2023 gives teacher gains over matched direct of $-0.07\%$, $-0.37\%$, and $-0.84\%$ for copper and +0.07\%, +0.10\%, and +0.92\% for WTI at $q=1,5,22$. Although 22-session WTI has a pointwise 95\% interval of $[0.10, 1.72]\%$, six-test Holm adjustment raises its $p$-value from 0.0302 to 0.1812, and persistence beats both networks in all six cells.

\begin{table}[tbp]
\centering
\small
\caption{Full native-unit historical RMSE across all seven compact-panel models (2013--2025; identical forecast origins per row). Joint and CI denote the joint-channel and channel-independent patch attention benchmarks, respectively. Native units are USD/lb (copper), USD/bbl (WTI), and USD/oz (gold).}
\label{tab:all-errors}
\begin{tabular}{llrrrrrrr}
\toprule
Market & $q$ & Persist. & Ridge & Boost & Joint & CI & Direct & Teacher \\
\midrule
Copper & 1  & 0.0628 & 0.0639 & 0.0632 & 0.0656 & 0.0641 & 0.0642 & 0.0643 \\
       & 5  & 0.1379 & 0.1444 & 0.1414 & 0.1485 & 0.1413 & 0.1436 & 0.1436 \\
       & 22 & 0.2449 & 0.2674 & 0.2838 & 0.2756 & 0.2572 & 0.2680 & 0.2708 \\
\addlinespace[2pt]
WTI    & 1  & 1.33   & 1.35   & 1.34   & 1.38   & 1.35   & 1.36   & 1.37   \\
       & 5  & 2.81   & 2.94   & 2.89   & 2.97   & 2.88   & 2.96   & 2.96   \\
       & 22 & 5.41   & 5.99   & 5.46   & 5.95   & 5.61   & 5.88   & 5.84   \\
\addlinespace[2pt]
Gold   & 1  & 22.30  & 22.87  & 22.25  & 23.27  & 22.85  & 22.83  & 22.86  \\
       & 5  & 47.96  & 50.74  & 49.11  & 52.80  & 48.61  & 48.83  & 48.93  \\
       & 22 & 100.72 & 104.14 & 97.01  & 107.17 & 97.23  & 105.46 & 105.49 \\
\bottomrule
\end{tabular}
\end{table}

\begin{table}[tbp]
\centering
\small
\caption{Eligible forecast origins per horizon in the development-market rolling splits. Training and validation columns show ranges across copper, WTI, and gold; test columns report distinct market dates before averaging seed losses.}
\label{tab:design-splits}
\begin{tabular}{lrrrrr}
\toprule
Test year & Training & Validation & Copper & WTI & Gold \\
\midrule
2013 & 1,120--1,121 & 228      & 230 & 230 & 230 \\
2015 & 1,489        & 230      & 230 & 230 & 230 \\
2017 & 1,488        & 228      & 229 & 229 & 229 \\
2019 & 1,485        & 228--229 & 230 & 230 & 230 \\
2021 & 1,485--1,486 & 231      & 230 & 230 & 230 \\
2023 & 1,486--1,487 & 229      & 229 & 228 & 229 \\
2025 & 1,487        & 230      & 230 & 230 & 230 \\
\midrule
Historical total  &              &     & 1,608 & 1,607 & 1,608 \\
2026 later period & 1,488--1,489 & 230 & 152   & 152   & 152   \\
\bottomrule
\end{tabular}
\end{table}

\begin{table}[tbp]
\centering
\small
\caption{Post hoc recurrent sensitivity allowing validation to select the untrained epoch-zero checkpoint (2021, 2023, and 2025 development folds, log-price units). Entries give percentage RMSE gains for the teacher against each reference; intervals and Holm $p$-values apply to the matched direct contrast.}
\label{tab:zero-recurrent}
\begin{tabular}{llrrrrrr}
\toprule
Market & $q$ & vs.\ Direct (\%) & 95\% CI & $p_{\rm Holm}$ & vs.\ Drift (\%) & vs.\ Persist.\ (\%) \\
\midrule
Copper & 1  & $+0.02$  & $[-0.32,\,0.38]$   & 1.0000 & $-0.33$  & $-0.34$  \\
       & 5  & $+0.36$  & $[-0.98,\,1.79]$   & 1.0000 & $-1.28$  & $-1.34$  \\
       & 22 & $+3.03$  & $[-1.96,\,8.46]$   & 0.6652 & $-1.85$  & $-2.72$  \\
\addlinespace[2pt]
WTI    & 1  & $+1.33$  & $[0.56,\,2.37]$    & 0.0210 & $-1.29$  & $-1.39$  \\
       & 5  & $+5.21$  & $[2.03,\,8.62]$    & 0.0359 & $-6.19$  & $-6.79$  \\
       & 22 & $+22.43$ & $[13.47,\,30.06]$  & 0.0013 & $-11.26$ & $-15.66$ \\
\addlinespace[2pt]
Gold   & 1  & $+0.68$  & $[0.07,\,1.43]$    & 0.1663 & $-0.06$  & $+0.13$  \\
       & 5  & $+3.24$  & $[0.75,\,6.28]$    & 0.0941 & $+0.51$  & $+1.48$  \\
       & 22 & $+2.61$  & $[-0.58,\,6.36]$   & 0.5060 & $+0.03$  & $+4.33$  \\
\bottomrule
\end{tabular}
\end{table}

\begin{table}[tbp]
\centering
\small
\caption{One-session forecast errors following scheduled FOMC statements (49 eligible events per market) versus matched non-event dates in the same calendar year, month, and weekday (167 control dates for copper/gold, 166 for WTI). Excess MSE change is measured as a percentage of matched persistence MSE; negative values indicate smaller excess error over persistence after statements.}
\label{tab:calendar-errors}
\begin{tabular}{lrrrr}
\toprule
 & Post-statement & Matched controls & \multicolumn{2}{c}{Change in excess MSE (\%)} \\
\cmidrule(lr){4-5}
Market & Teacher / Persist. & Teacher / Persist. & Teacher & Direct \\
\midrule
Copper & 0.0473 / 0.0476 & 0.0521 / 0.0519 & $-2.28$  & $+0.09$  \\
WTI    & 1.631 / 1.625   & 1.281 / 1.209   & $-11.03$ & $-10.96$ \\
Gold   & 21.80 / 22.00   & 19.70 / 18.54   & $-15.38$ & $-16.12$ \\
\bottomrule
\end{tabular}
\end{table}

\FloatBarrier
\section{Extended Econometric Inference and Regularization Audits}
\label{app:econometrics}

This appendix provides the detailed tables supporting the econometric inference and regularization sensitivity analyses in Sections~\ref{sec:dev-results} and~\ref{sec:transfer}. For the linear regularization audit, Table~\ref{tab:ridge-audit} compares the narrow baseline Ridge grid ($\{0.01, 0.1, 1.0\}$, hitting $1.0$ in 20/21 folds) against the expanded log-spaced grid ($\{0.01, 0.1, 1, 10, 100, 1000, 10^4\}$), showing +1.08\% to +7.00\% Ridge RMSE reductions across all nine development cells and eliminating all four compact-teacher wins against Ridge. On the 2026 protected twelve-market panel, Hansen's Model Confidence Set and Clark--West nested tests appear in Table~\ref{tab:mcs-protected}. Finally, Table~\ref{tab:econ-dev-suite} collects the development-market Clark--West nested tests (against persistence and against code-zeroing), Harvey--Leybourne--Newbold finite-sample DM tests (against matched direct training), and 3-seed ensemble risk decompositions.

\paragraph{Wide recurrent econometric and seed-ensemble checks.}
In the longer-trained 128-unit recurrent development panel (2021, 2023, and 2025), Clark--West tests against nested persistence are Holm-significant only in gold ($q=1,5,22$: $p_{\rm CW,Holm}=0.0306, 0.00010, 0.00005$). That margin reflects gold's positive secular drift (HLN-DM against training drift gives +0.12\% at $q=22$, $p=0.92$), while copper and WTI fail completely ($p_{\rm CW,Holm} \ge 0.91$). Averaging across the three recurrent seeds lowers WTI 22-session teacher RMSE by +5.89\% (seed variance equals 11.44\% of MSE) and direct RMSE by +9.27\% (seed variance equals 17.67\% of MSE). Even after ensembling, both 3-seed forecasts trail persistence by $-9.59\%$ for the teacher and $-35.85\%$ for direct training.

\begin{table}[tbp]
\centering
\caption{Expanded Ridge regularization sensitivity on the three development markets (2013--2025; identical forecast origins). \emph{Orig.}\ and \emph{Exp.}\ report native-unit RMSE for the narrow baseline grid $\lambda_{\rm ridge}\in\{0.01, 0.1, 1.0\}$ (saturating at $\lambda_{\rm ridge}=1.0$ in 20/21 folds) and expanded grid $\lambda_{\rm ridge}\in\{0.01, 0.1, 1, 10, 100, 1000, 10^4\}$. Relative gains (\emph{Exp.\ vs.\ Orig.}, \emph{Teach.\ vs.\ Orig.}, \emph{Teach.\ vs.\ Exp.}) are in percent (\%). Expanding the grid improves Ridge in all 9/9 cells ($+1.08\%$ to $+7.00\%$) and flips compact teacher wins against Ridge from 4/9 to \textbf{0/9}. Two-sided $p$-values use Harvey--Leybourne--Newbold finite-sample DM tests at horizon bandwidth.}
\label{tab:ridge-audit}
\begingroup\footnotesize\setlength{\tabcolsep}{3.2pt}
\begin{tabular}{llrrrrrrr}
\toprule
Market & $q$ & Orig. & Exp. & Exp.\ vs.\ Orig. & $p_{\rm HLN}$ & Teach.\ vs.\ Orig. & Teach.\ vs.\ Exp. & $p_{\rm HLN}$ \\
\midrule
Copper & 1  & 0.0639 & 0.0631 & $+1.29$ & 0.0101 & $-0.55$ & $-1.86$ & $<0.0001$ \\
       & 5  & 0.1444 & 0.1393 & $+3.52$ & 0.0452 & $+0.56$ & $-3.06$ & 0.0025 \\
       & 22 & 0.2674 & 0.2486 & $+7.00$ & 0.0866 & $-1.28$ & $-8.90$ & 0.0009 \\
\addlinespace[2pt]
WTI    & 1  & 1.349  & 1.334  & $+1.08$ & 0.0055 & $-1.21$ & $-2.32$ & $<0.0001$ \\
       & 5  & 2.943  & 2.845  & $+3.34$ & 0.0025 & $-0.62$ & $-4.09$ & 0.0002 \\
       & 22 & 5.986  & 5.645  & $+5.68$ & 0.0103 & $+2.40$ & $-3.48$ & 0.1158 \\
\addlinespace[2pt]
Gold   & 1  & 22.87  & 22.38  & $+2.11$ & 0.0007 & $+0.03$ & $-2.13$ & 0.0266 \\
       & 5  & 50.74  & 48.61  & $+4.21$ & 0.0230 & $+3.57$ & $-0.66$ & 0.4909 \\
       & 22 & 104.14 & 101.13 & $+2.89$ & 0.1307 & $-1.29$ & $-4.31$ & 0.0129 \\
\bottomrule
\end{tabular}
\endgroup
\end{table}

\begin{table}[tbp]
\centering
\small
\caption{Protected 2026 twelve-market econometric evaluation ($n=152$ union dates, persistence-normalized MSE across all 36 market--horizon cells). Hansen Model Confidence Set ($T_{\max}$, 4,999 synchronized circular-block draws) eliminates both compact neural arms and \texttt{Chronos-Bolt-Tiny} at $p=0.0070$; \emph{MCS rank} reflects Hansen $T_{\max}$ reverse elimination order rather than raw normalized MSE order. One-sided Clark--West (CW) tests evaluate each model against nested zero-change persistence.}
\label{tab:mcs-protected}
\begingroup\footnotesize\setlength{\tabcolsep}{4pt}
\begin{tabular}{lrrrrrr}
\toprule
Model & Norm.\ MSE & MCS rank & $p_{\rm MCS}$ & $\widehat{\mathcal{M}}_{90\%}$ / $\widehat{\mathcal{M}}_{95\%}$ & CW & $p_{\rm CW}$ \\
\midrule
Training drift (\texttt{drift\_train}) & 0.9933 & 1 & 1.0000 & Yes / Yes & $+2.50$ & 0.0063 \\
Persistence                            & 1.0000 & 2 & 0.2894 & Yes / Yes & ---     & ---    \\
Pooled OHLCV redesign                  & 1.0040 & 3 & 0.2894 & Yes / Yes & $-1.68$ & 0.9539 \\
Validation-selected simple menu        & 1.0121 & 4 & 0.2894 & Yes / Yes & $-0.09$ & 0.5353 \\
Compact teacher (\texttt{slff})        & 1.2358 & 5 & 0.0070 & No / No   & $+0.32$ & 0.3744 \\
Compact direct                         & 1.2542 & 6 & 0.0070 & No / No   & $+0.33$ & 0.3688 \\
\texttt{Chronos-Bolt-Tiny}             & 1.1797 & 7 & 0.0070 & No / No   & $-2.19$ & 0.9857 \\
\bottomrule
\end{tabular}
\endgroup
\end{table}

\begin{table}[tbp]
\centering
\caption{Development-market econometric suite (2013--2025 historical folds): Clark--West (CW) nested tests of compact teacher (\texttt{slff}) versus persistence and versus its own code-zeroed restriction (\texttt{slff\_zero}), Harvey--Leybourne--Newbold (HLN) finite-sample DM tests of teacher versus matched direct supervision (two-sided, horizon bandwidth), and 3-seed ensemble versus single-seed RMSE gains relative to persistence. Holm $p$-values adjust across the nine market--horizon cells within each family.}
\label{tab:econ-dev-suite}
\begingroup\footnotesize\setlength{\tabcolsep}{3.5pt}
\begin{tabular}{llrrrrrrrr}
\toprule
 & & \multicolumn{2}{c}{CW vs.\ Pers.} & \multicolumn{2}{c}{CW vs.\ $e_t=0$} & \multicolumn{2}{c}{HLN vs.\ Dir.} & \multicolumn{2}{c}{3-Seed Ens.} \\
\cmidrule(lr){3-4}\cmidrule(lr){5-6}\cmidrule(lr){7-8}\cmidrule(lr){9-10}
Market & $q$ & Stat & $p_{\rm Holm}$ & Stat & $p_{\rm Holm}$ & Stat & $p_{\rm Holm}$ & vs.\ 1-seed & vs.\ Pers.\ (\%) \\
\midrule
Copper & 1  & $+0.17$ & 1.000 & $+0.49$ & 1.000 & $-1.14$ & 1.000 & $+1.11\%$ & $-1.22$ \\
       & 5  & $-0.35$ & 1.000 & $-2.63$ & 1.000 & $-0.10$ & 1.000 & $+1.06\%$ & $-3.04$ \\
       & 22 & $+1.10$ & 0.855 & $-1.84$ & 1.000 & $-1.61$ & 0.866 & $+2.69\%$ & $-7.61$ \\
\addlinespace[2pt]
WTI    & 1  & $+0.84$ & 0.997 & $-0.61$ & 1.000 & $-0.54$ & 1.000 & $+0.98\%$ & $-1.68$ \\
       & 5  & $-0.01$ & 1.000 & $-1.99$ & 1.000 & $-0.44$ & 1.000 & $+1.08\%$ & $-4.18$ \\
       & 22 & $+1.65$ & 0.398 & $-1.37$ & 1.000 & $+1.83$ & 0.607 & $+1.31\%$ & $-6.56$ \\
\addlinespace[2pt]
Gold   & 1  & $+0.48$ & 1.000 & $-0.86$ & 1.000 & $-0.97$ & 1.000 & $+1.04\%$ & $-1.45$ \\
       & 5  & $+1.70$ & 0.398 & $+0.76$ & 1.000 & $-0.40$ & 1.000 & $+1.33\%$ & $-0.65$ \\
       & 22 & $+1.16$ & 0.855 & $+1.52$ & 0.577 & $-0.06$ & 1.000 & $+2.05\%$ & $-2.58$ \\
\bottomrule
\end{tabular}
\endgroup
\end{table}

\clearpage
\section{Public Data Provenance and Reproducibility}
\label{app:provenance}

All raw inputs, split manifests, dated prediction ledgers, training scripts, and verification checksums are archived in the public replication repository (\url{https://github.com/abhijitmjj/SLFF}, under \texttt{replication/} and \texttt{slff/}), with every upstream price file verified by Git blob SHA-1 and raw SHA-256 hash. The fifteen development and external futures series, together with \texttt{OVX} and \texttt{GVZ}, come from frozen snapshots of Zeri's Yahoo Finance commodity futures repository (commit \nolinkurl{1244cfde0d2b18ece8f7e7b8f08cb38508668b29}, closes through 23 October 2026), documented in \nolinkurl{data/prices_manifest.json} and \nolinkurl{breadth/data_external/manifest.json}. Macroeconomic and factor-audit series consist of frozen November 2026 FRED extracts (\texttt{DGS2}, \texttt{DGS10}, \texttt{DEXUSEU}) paired with per-date as-of calendars (\nolinkurl{data/aux_asof_origins.csv}), EIA weekly crude oil stocks (\texttt{WCESTUS1}), and Federal Reserve FOMC meeting dates (\nolinkurl{data/fomc_calendar_extract.csv}).

For the contract-identified sensitivity probe, we archive frozen \texttt{pysystemtrade} multiple-price CSVs for \texttt{COPPER}, \texttt{GOLD}, and \texttt{CRUDE\_W} (commit \nolinkurl{bbf5cf823e16be1cca27493a94099eb8cf33f6e7}) under \nolinkurl{contract_check/}. The zero-shot foundation comparator uses Amazon's frozen \texttt{Chronos-Bolt-Tiny} revision \nolinkurl{f6ff2d2ba9168d498c015bc8dd07e3b395b31b3f} from 28 November 2024 (\texttt{model.safetensors} SHA-256 recorded in \nolinkurl{studies/foundation/README.md}). All 734 unmodified retained files in \texttt{replication/} match their archived SHA-256 digests in \texttt{SHA256SUMS.txt}. Separate contract-roll files (61 in total) reside in the standalone companion repository \citep{gupta2026rolls}, while \nolinkurl{src/evaluate.py} carries a documented \texttt{pandas} 3.0 Copy-on-Write array-mutability patch covered by automated tests. Archived forecast ledgers allow full reproduction of every table, test, and figure without neural retraining.

\end{document}